\documentclass{jfm}

\usepackage{graphicx} 

\usepackage{amsmath}
\usepackage{amssymb}
\usepackage{bm}
\usepackage{bbm}
\usepackage{comment}
\usepackage{tikz}
\usetikzlibrary{backgrounds, intersections}

\newcommand{\diff}{\mathrm{d}}
\newcommand{\Diff}{\mathrm{D}}

\title{The shape and stability of fluid interfaces in two-phase porous-media flow}

\author{Mathias Klahn\aff{1} and Joachim Mathiesen\aff{1,2}}

\affiliation{\aff{1}Niels Bohr Institute, University of Copenhagen, Copenhagen, Denmark, \aff{2}The Njord Centre, Departments of Geosciences and Physics, University of Oslo, Oslo, Norway}

\begin{document}
	
	\maketitle
	
	\begin{abstract}
		In two-phase porous-media flow, the ability of one fluid to displace the other depends crucially on the shape of their shared interface. In spite of this, the shape is essentially only known when the surface tension force is much stronger than its viscous and gravitational counterparts, and the wetting properties are everywhere the same; then, the interface is circular in 2D and spherical in 3D. When the Bond ($\text{Bo}$) and capillary ($\text{Ca}$) numbers are finite, little is known about the shape of the interface. The purpose of this paper is to improve the situation in two dimensions. To do so, we first derive a differential equation which makes it clear how a static interface's shape is affected by surface tension, gravity and viscosity. Next, we consider the important special case where Bo is finite and the flow is negligible. The equation for the interface shape then simplifies to the equation governing the motion of a simple pendulum. Based on a new, detailed stability analysis, we show that the pressure difference that can be sustained by the interface at its point of instability is highly dependent on the opening's orientation relative to gravity. In addition, the pressure difference is in many cases an order of magnitude smaller than what is predicted by the circular approximation. Furthermore, we compute the distribution of the sustainable pressure difference of a random opening, and use the result to unify two seemingly different mean field theories for the largest stable size of trapped fluid cluster.
	\end{abstract}

	\section{Introduction}\label{sec:introduction}
	The characteristics of two-phase flows in porous media depend fundamentally on the geometry of the fluid interfaces. This is so, because an interface's mean curvature determines the pressure difference that can be sustained within a given pore opening; see, e.g., Section 1.2 in the book by \cite{Blunt2017}. When the surface tension force is much stronger than its gravitational and viscous counterparts and the wetting properties of the medium are everywhere the same, minimization of surface area implies that interfaces must have constant curvature. In this limit, interfaces are therefore circular in 2D and spherical in 3D, rendering the calculation of the pressure difference across an interface trivial. For these reasons, two-dimensional methods for flow simulations based on elementary geometric constructions make use of circular interfaces. These models originated with the work of \citeauthor{CieplakRobbins1988} (\citeyear{CieplakRobbins1988}, \citeyear{CieplakRobbins1990}), and recent work by, e.g., \cite{WangEtAl2023}, \cite{KlahnEtAl2026} and \cite{PrimkulovEtAl2026} shows that the circular approximation remains a useful one in many relevant cases. On the other hand, since the exact interface is not known, the accuracy of the circular approximation for finite Bond and capillary numbers is still unclear, and its application requires case-by-case validation. Importantly, not even the qualitative effects of gravity and viscosity on the interface shape seem to be known at present.

	When one fluid displaces the other in such a way that the motion on the macroscopic scale is slow, the motion on the pore scale often happens through jumps, a phenomena first described by \cite{Haines1930}. When an opening bursts, the flow is not halted before the invading fluid encounters an opening that can sustain a larger pressure difference (relative to the additional gravitational weight in the new position in a gravity-driven flow), and one would therefore naturally expect that the distribution of the jump lengths is related to the distribution of the maximal pressure difference that can be sustained by a random opening. As has been shown by \cite{MaaloyEtAl1992} (see also \cite{MaaloyEtAl2021}) this is indeed the case, and determining the distribution of the maximally sustainable pressure is therefore of interest to a wide variety of porous media flows. Naturally, with the exact interface being currently unknown, this has not been done previously.

	Recent experimental results for flows in mixed-wet conditions add to the motivation for studying interface geometry. Using high-resolution x-ray imaging to resolve the flow of oil and brine through a Bentheimer sandstone, \cite{LinEtAl2019} demonstrated that the interfaces in that case resembled minimal surfaces, typically having small mean curvature but finite, negative Gaussian curvature. The latter implies that the interfaces have curvatures of opposite signs in orthogonal directions, leaving the fluid phases well-connected and thus providing an explanation for the favorable recovery rates often found in mixed-wet systems (see their Section D as well as Section (e) of \cite{Scanziani2020}). Lin et al. did, however, not find an explanation for the interface shape, and concluded that ``current pore-scale models and theoretical analysis generally do not even entertain the possibility of saddle-shaped interfaces''. While the modeling of the phenomena has since been improved by the S-shape interface model of \cite{IrannezhadEtAl2023}, their conclusion remains true in relation to the theoretical development of interface geometry. There currently exists no equation from which the interface shape can be computed and from which intuition can be developed.

	A theoretical investigation of the shape of fluid interfaces in porous media thus appears desirable. Fortunately, outside of porous-media flow, there exists a rich literature on fluid interfaces, providing a natural starting point for improving the situation. The most comprehensive treatment of interface shape is perhaps that found in the work by \cite{HigginsScriven1979} (see also \cite{HigginsEtAl1977}). Higgins \& Scriven considered the problem in two dimensions and formulated it in both rectangular, streamline and arclength coordinates. From their analysis it is clear that an equation for the interface shape must involve the fluid velocity, such that the equation generally has to be solved in conjunction with the equations governing the motion of the fluids. Despite this complication, having an equation for the interface shape is still of value, not the least because it provides qualitative insights and clarifies which effects are being neglected when making the circular approximation. In that regard the arclength approach is believed to be the most promising candidate. The rectangular formulation suffers from the fact that the interface needs to be a single valued function of the ``horizontal'' coordinate, and the streamline approach is not always useful, since the interface is not guaranteed to be a streamline. For example, it does not work for the case where there is no flow. The arclength option was, however, only considered very briefly by Higgins \& Scriven, and they left their equation for the interface shape completely implicit (see their equation (3.4) as well as the paragraph following their equation (3.6)).

	In this paper, we study the geometry of static fluid interfaces in two dimensions. To that end, we first derive an equation for an interface's shape in terms of its arclength. While conceptually covered already by \cite{HigginsScriven1979}, the explicit form of this equation is new and clarifies how gravity, viscous forces and nonlinear advection affect interface geometry. Based on this equation, we then study the special case where flow is absent. For this case, the interface equation can be solved independently of the Navier-Stokes and continuity equations, and we first demonstrate that the shape of the exact interface often differs substantially from the circular approximation when surface tension and gravity are comparable in magnitude. Next, based on a new stability analysis, we show that the curvature--and therefore pressure difference--that can be sustained by the exact interface just before becoming unstable is often significantly smaller than the corresponding curvature predicted by the circular approximation. Considering a porous medium consisting of non-overlapping circular obstacles, we finally compute the probability density function (PDF) for the curvature at the point of instability for an interface in a random opening and discuss the physical origins of the differences and similarities of the PDFs for the exact and circular interfaces. The difference allows us to unify two different mean field theories for the largest possible size of a trapped fluid cluster.

	The remainder of this paper is organized as follows: in Section \ref{sec:physicalSystem}, we specify the physical system that we consider. In Section \ref{sec:interfaceEquation} we derive the equation for the interface shape, and in Section \ref{sec:noFlowCase} we study the exact interface in the absence of flow. Conclusions are drawn in Section \ref{sec:conclusions}.

	\section{Physical system and governing equations}\label{sec:physicalSystem}
	We consider a static interface between the two fluids in a gravity-driven, two-phase porous-media flow in two spatial dimensions, $\bm{\hat{x}}$ and $\bm{\hat{y}}$. Such interfaces occur, for example, when a cluster of fluid is trapped in the medium, or at the (temporarily) stagnant parts of an invasion front. The interface being static requires that the fluid velocity normal to the interface is zero. Apart from this assumption, we keep our analysis as general as possible and allow the velocity field to vary both in space and time.

	Throughout this work we assume that the two fluids are strictly immiscible such that their interface is sharp and has zero width. This is, of course, an abstraction, for due to diffusion the fluids are really separated by a layer of finite extent in which molecules of both fluids are present. Since the width typically corresponds to the size of a few molecules, it is, however, completely negligible on the pore scale. As such, the zero-width assumption is extremely accurate for all practical purposes.

	As for the variables describing the fluids, we choose the coordinate system such that $\bm{\hat{y}}$ is parallel with the gravitational acceleration, that is, $\bm{g} = g \bm{\hat{y}}$. Moreover, we let $\gamma$ denote the surface tension between the two fluids, and we let $\theta_0$ stand for the contact angle. To make this precise, we label the two sides of the interface by ``in'' and ``out'', and we measure $\theta_0$ as the angle between the solid and the interface on the ``in''-side. While all numerical examples given below will be for equally wetting fluids ($\theta_0 = \pi/2$), our derivations hold for arbitrary contact angles, allowing us to discuss the effect that wetting will have on the results. Finally, we denote the mass densities of the fluids by $\rho_\text{in}$ and $\rho_\text{out}$, and the dynamic viscosities by $\mu_\text{in}$ and $\mu_\text{out}$, the subscripts being self-explanatory.

\begin{figure}
		\centering
		\includegraphics[scale=0.70]{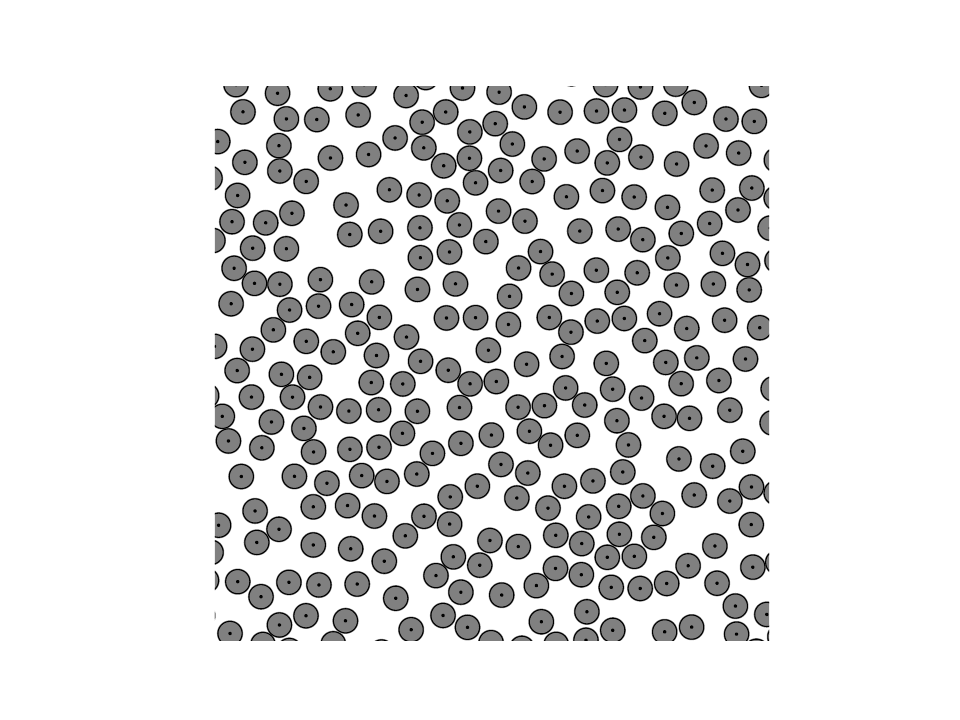}
		\caption{An illustration of the type of porous medium considered in this paper. The medium consist of non-overlapping circular obstacles all having the same radius, $r$. The medium is constructed by successively placing circles at random positions inside a rectangular domain such that no two obstacles are closer than one tenth of a circle radius to each other.}
		\label{fig:obstacleConfiguration}
	\end{figure}

	Throughout this paper we consider porous media consisting of non-overlapping circular obstacles as shown in Figure \ref{fig:obstacleConfiguration}. To generate an obstacle configuration, we successively place obstacles at random positions inside a large rectangular region such that no two obstacle centers are closer than $2r + d_\text{min}$. Here $r$ is the circle radius and $d_{\text{min}} \equiv r/10$. We terminate the process when the porosity (i.e., the normalized area not occupied by the obstacles) becomes smaller than $0.6$. We emphasize that the specific structure of the medium is unimportant for the equations derived in Section \ref{sec:interfaceEquation}; only in Section \ref{sec:noFlowCase}, where numerical results are presented, will the structure come into play.

	\subsection{Governing equations}\label{subsec:governingEquations}
	In either fluid, the motion is governed by the Navier-Stokes equation
	\begin{equation}\label{eq:navierStokes}
		\rho \frac{\Diff \bm{u}}{\Diff t} = \rho \bm{g} - \nabla p + \mu \nabla^2 \bm{u},
	\end{equation}
	where we have suppressed the subscripts of $\rho$ and $\mu$ for convenience. In this equation, $\bm{u}$ and $p$ are the velocity and pressure fields in the fluid, respectively. We assume both fluids to be incompressible, and $\bm{u}$ must therefore satisfy the continuity equation
	\begin{equation}\label{eq:contEq}
		\nabla \cdot \bm{u} = 0
	\end{equation}
	to ensure mass conservation. We note that the convective term contained in the left hand side of \eqref{eq:navierStokes} is typically neglected in descriptions of porous-media flows, because the average motion is indeed very slow. In this work, however, we choose to keep this term for two reasons. First of all, there is no guarantee that the term is in fact negligible in the vicinity of the interface; while it is fairly safe to assume that the average fluid motion is slow, the variations in geometry on the pore scale may locally lead to large velocity gradients that cannot be excluded a priori. Secondly, keeping the convective term leaves our description of the interface general, allowing for applications outside of porous-media flow.

	\subsection{Boundary conditions}\label{subsec:BCs}
	At the interface, $\bm{u}$ and $p$ are subject to a number of constraints. To specify these, we denote the interface curve by $\bm{r}_\text{int}$ and let $\bm{\hat{t}}_{\text{int}}$ and $\bm{\hat{n}}_{\text{int}}$ be the local tangent and normal vectors along the interface, respectively, with $\bm{\hat{n}}_{\text{int}}$ pointing from the ``in''-side to the ``out''-side. In addition, we let square brackets, $[\cdot]$, measure the discontinuity of a function across the interface. That is, for any function $f$ we define
	\begin{equation}\label{eq:differenceOperator}
		[f]
		=
		\lim_{\delta \downarrow 0} \bigg( 
		f(\bm{r}_\text{int} - \delta \bm{\hat{n}}_{\text{int}}) - f(\bm{r}_\text{int} + \delta \bm{\hat{n}}_{\text{int}}) \bigg),
	\end{equation}
	the limit being possible because we assume the interface width to vanish.

	Now, away from the points of contact with the solid obstacles, the assumption that the interface is static implies that the normal velocity at the interface must be zero. We must therefore have $\bm{u} \cdot \bm{\hat{n}}_{\text{int}} = 0$ at the interface. We additionally assume the velocity field to be continuous at the interface, i.e., $[ \bm{u} ] = 0$. Finally, conservation of momentum implies that the relation
	\begin{equation}\label{eq:stressBalance}
		\gamma \kappa_{\text{int}} \hat{\mathbf{n}}_{\text{int}}
		=
		\Big[ -p \hat{\mathbf{n}}_{\text{int}} + \mu \big( \nabla \mathbf{u} + (\nabla \mathbf{u})^T \big) \hat{\mathbf{n}}_{\text{int}} \Big].
	\end{equation}
	must hold at the interface (see, e.g., Section 1.1.2 in the book by \cite{GrossReusken2011}). Here $\kappa_{\text{int}}$ is the curvature of the interface, and we note that this relation means that the discontinuity in the normal stress at the interface is balanced by the surface tension force, while the tangential stress at the interface must be continuous.

	At the points where the interface and the solid obstacle intersect, we require the two curves to make the angle $\theta_0$. We enforce this through the condition
	\begin{equation}\label{eq:contactAngle}
		\bm{\hat{t}}_{\text{int}} \cdot \bm{\hat{t}}_{\text{sol}}
		=
		\cos(\theta_0),
	\end{equation}
	in which $\bm{\hat{t}}_{\text{sol}}$ is the tangent vector of the solid.

	\section{An equation for the interface shape}\label{sec:interfaceEquation}
	In this section, we derive a differential equation governing the shape of the interface between the two fluids. Specifically, we show that the so-called turning angle (defined below) satisfies a second-order differential equation with respect to the arclength of the interface. While this equation is conceptually equivalent to equation (3.4) of \cite{HigginsScriven1979}, our presentation differs from theirs by being explicit; that is to say, Higgins \& Scriven combined all terms of the equation's right hand side into a single generic functional, for which they did not give an actual expression, leaving the equation useless in practice. In addition, our choice of the coordinate system $(\bm{\hat{x}}, \bm{\hat{y}})$ leads to a simpler form of the equation. As we shall discuss later, this opens for an interesting physical analogy between fluid interfaces and mechanical pendulums.

	To derive the equation, we first introduce a curvilinear coordinate system, in which the interface arclength is the first coordinate, the second being the normal distance from the interface. In these coordinates, the governing equations and boundary conditions turn out particularly simple, and the equation for the interface shape naturally follows from the normal component of \eqref{eq:stressBalance}, since the curvature predicts how the interface evolves with its arclength. We eliminate the pressure field utilizing \eqref{eq:navierStokes} such that--apart from geometrical variables--the final form of the equation only involves the velocity field, allowing for straightforward interpretations. We note that this would not be possible if we had kept the pressure, since this quantity is determined by, and hence dependent on, the velocity field.

	\subsection{An interface-following coordinate system}\label{subsec:curvilinearCoordinates}
\begin{figure}
		\centering
		\input{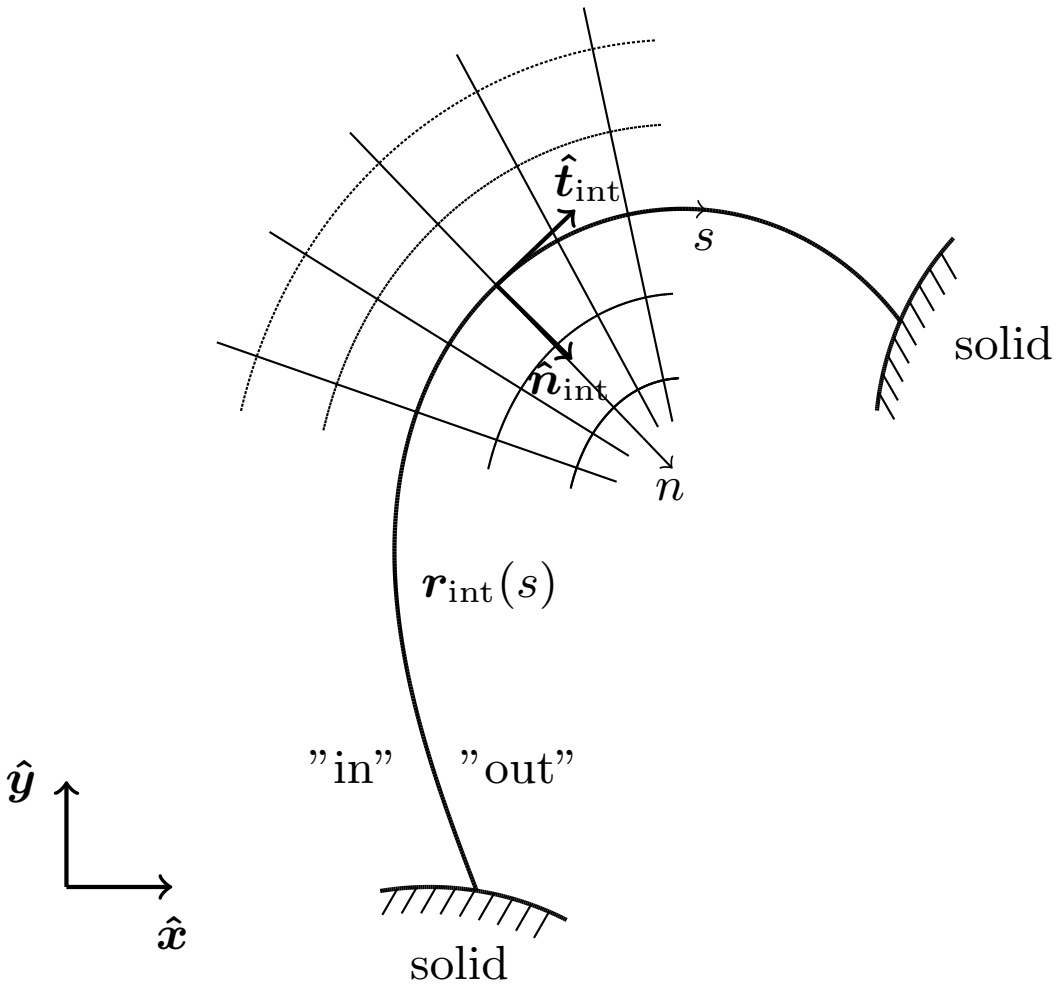}
		\caption{A sketch of the curvilinear coordinate system used to derive the shape of the interface between the two fluids. $s$ measures the arclength along the interface curve, $\bm{r}_\text{int}(s)$, while $n$ measures the normal distance to the curve. The direction of increasing $s$ is chosen such that the normal vector, $\bm{\hat{n}}_{\text{int}}$, points from the ``inner'' fluid to the ``outer'' fluid. The hatched lines illustrate the solids to which the interface adheres.}
		\label{fig:curvilinearCoordinateSystem}
	\end{figure}

	Letting $s$ denote the arclength of the interface, we define the interface's tangent and normal vectors as
	\begin{equation}\label{eq:tangentAndNormalDef}
		\bm{\hat{t}}_{\text{int}}
		\equiv 
		\frac{\diff \bm{r}_\text{int}}{\diff s}
		\qquad \qquad \qquad 
		\text{and}
		\qquad \qquad \qquad 
		\bm{\hat{n}}_{\text{int}}
		\equiv
		\bm{\hat{t}}_{\text{int}} \times \bm{\hat{z}}.
	\end{equation}
	By construction, both of these vectors have length $1$. The unit vector in the $z$-direction, $\bm{\hat{z}} \equiv \bm{\hat{x}} \times \bm{\hat{y}}$, is introduced here to have a mathematical expression for the normal vector; geometrically, $\bm{\hat{n}}_{\text{int}}$ is simply obtained from $\bm{\hat{t}}_{\text{int}}$ by rotating the latter by 90 degrees in the clockwise direction. The coordinate system $(\bm{\hat{t}}_{\text{int}}, \bm{\hat{n}}_{\text{int}})$ is illustrated in Figure \ref{fig:curvilinearCoordinateSystem}, and readers familiar with differential geometry will recognize it as the planar version of the Frenet-Serret frame. We let $n$ denote the normal distance from the interface, such that the point in space corresponding to the coordinates $(s,n)$ is given by
	\begin{equation}\label{eq:snPointIdentification}
		\bm{r}(s,n)
		=
		\bm{r}_\text{int}(s)
		+
		n \bm{\hat{n}}_{\text{int}}(s).
	\end{equation}
	This way of identifying points remains unique only as long as $n$ is smaller than the local radius of curvature. For the present purpose, this is, however, not a problem, since the interface always has a finite curvature, and because we are interested in the dynamics in its vicinity only. Expressions for the differential operators needed in the present work are derived in terms of $s$, $n$, $\bm{\hat{t}}_{\text{int}}$ and $\bm{\hat{n}}_{\text{int}}$ in Appendix \ref{app:vectorIdentities}.

	It follows from taking the $s$-derivative of the relation $|\bm{\hat{t}}_{\text{int}}| = 1$ that  the $s$-derivative of the tangent vector must be proportional to the normal vector. The curvature of the interface, $\kappa_{\text{int}}$, is defined as the constant of proportionality, i.e.
	\begin{equation}\label{eq:curvatureDef}
		\frac{\diff \bm{\hat{t}}_{\text{int}}}{\diff s}
		=
		\kappa_{\text{int}} \bm{\hat{n}}_{\text{int}},
	\end{equation}
	and one can check that this definition is in agreement with how the interface curvature is used in \eqref{eq:stressBalance}. The interface's curvature thus provides the link between the hydrodynamic and geometric sides of the problem, as stated previously. It is, however, inconvenient to express the interface directly in terms of the curvature. Instead, we introduce the turning angle, $\phi$, as the angle between $\bm{\hat{t}}_{\text{int}}$ and $\bm{\hat{x}}$. Writing
	\begin{equation}\label{eq:turningAngleDef}
		\bm{\hat{t}}_{\text{int}}
		=
		\cos(\phi ) \bm{\hat{x}}
		+ 
		\sin(\phi ) \bm{\hat{y}},
	\end{equation}
	it follows from differentiation and the definition \eqref{eq:curvatureDef} that
	\begin{equation}\label{eq:phiDiff}
		\frac{\diff \phi}{\diff s} 
		= 
		- \kappa_{\text{int}}.
	\end{equation}
	In combination with the relations $\diff x / \diff s = \cos(\phi)$ and $\diff y / \diff s = \sin(\phi)$ this provides a straightforward way of computing the interface shape, once an expression for the curvature has been found.

	\subsection{The interface equation}
	With the coordinate system in place, we go on to derive the equation governing the shape of the interface. To that end, we first write the velocity field as
	\begin{equation}
		\bm{u}
		=
		u_t \bm{\hat{t}}_{\text{int}}
		+ 
		u_n \bm{\hat{n}}_{\text{int}}.
	\end{equation}
	In this connection we emphasize that while $u_t$ and $u_n$ both depend on $s$ as well as $n$, the basis vectors $\bm{\hat{t}}_{\text{int}}$ and $\bm{\hat{n}}_{\text{int}}$ only depend on $s$. Using this notation, it follows from the expression \eqref{eq:gradu} for the tensor derivative of a vector field that the normal component of \eqref{eq:stressBalance} is given by
	\begin{equation}\label{eq:normalStressBalance}
		\gamma \kappa_\text{int}
		= 
		[-p]
		+
		\bigg[ 2 \mu \frac{\partial u_n}{\partial n} \bigg].
	\end{equation}
	To eliminate the pressure from this equation, we differentiate it with respect to the arclength. Using the definition of the turning angle \eqref{eq:turningAngleDef} we then find that
	\begin{equation}\label{eq:phiEq1}
		\begin{aligned}
			\gamma \frac{\diff^2 \phi}{\diff s^2}
			& = \bigg[ \frac{\partial p}{\partial s} \bigg] - \bigg[ 2\mu \frac{\partial^2 u_n}{\partial s \partial n} \bigg] \\
			& = \big[ (\nabla p) \cdot \bm{\hat{t}}_{\text{int}} \big] - \bigg[ 2\mu \frac{\partial^2 u_n}{\partial s \partial n} \bigg] \\
			& = \underbrace{[\rho \bm{g} \cdot \bm{\hat{t}}_{\text{int}}]}_{\equiv T_1}
			+ 
			\underbrace{
				\bigg[ 
				\mu  \nabla^2 \bm{u} \cdot \bm{\hat{t}}_{\text{int}} 
				- 
				2 \mu \frac{\partial^2 u_n}{\partial s \partial n} 
				\bigg]}_{\equiv T_2}
			-
			\underbrace{\bigg[ \rho  \frac{\Diff \bm{u}}{\Diff t}  \cdot \bm{\hat{t}}_{\text{int}} \bigg]}_{\equiv T_3}.
		\end{aligned}
	\end{equation}
	Here, the second equality follows from the expression for the gradient \eqref{eq:snGradient} evaluated at $n = 0$, while the third equality is implied by the Navier-Stokes equation \eqref{eq:navierStokes}. To make progress from here, we evaluate the terms $T_1$, $T_2$ and $T_3$ one at a time. The first term is very simple and can be calculated directly:
	\begin{equation}\label{eq:T1}
		T_1 
		=
		[\rho \bm{g} \cdot \bm{\hat{t}}_{\text{int}}]
		=
		[ \rho ] g \bm{\hat{y}} \cdot (\cos(\phi) \bm{\hat{x}} + \sin(\phi) \bm{\hat{y}})
		=
		[\rho] g \sin(\phi).
	\end{equation}
	The second term is slightly more complicated, and its evaluation requires a few steps. First, we rewrite the Laplacian of $\bm{u}$ as
	\begin{equation}
		\nabla^2 \bm{u}
		=
		\nabla (\nabla \cdot \bm{u})
		-
		\nabla \times (\nabla \times \bm{u})
		=
		- \nabla \times \bm{\omega},
	\end{equation}
	where the second equality follows from the continuity equation \eqref{eq:contEq} and the definition of the vorticity, $\bm{\omega} \equiv \nabla \times \bm{u}$. Using the expression for the curl operator in curvilinear coordinates \eqref{eq:snCurl} it can be shown that
	\begin{equation}\label{eq:vorticity}
		\bm{\omega}
		=
		\underbrace{\frac{1}{1 - \kappa_\text{int} n} \bigg( \frac{\partial u_n}{\partial s} - \frac{\partial}{\partial n} \bigg( \big( 1 - \kappa n\big) u_t \bigg) \bigg)}_{\equiv \omega_z} \bm{\hat{z}}.
	\end{equation}
	As a consequence, applying the curl operator to the vorticity itself yields
	\begin{equation}
		T_2
		=
		- \bigg[ \mu \frac{\partial \omega_z}{\partial n} 
		+ 
		2 \mu \frac{\partial^2 u_n}{\partial s \partial n}
		\bigg].
	\end{equation}
	The general expression for the $n$-derivative of $\omega_z$ is quite long. At the interface the expression can, however, be simplified substantially using the assumption that $u_n = 0$ as well as the tangential component of \eqref{eq:stressBalance}. In curvilinear coordinates the latter reads
	\begin{equation}\label{eq:tangentialStressBalance}
		\bigg[\mu \bigg( \frac{\partial u_t}{\partial n} + \kappa_{\text{int}} u_t \bigg) \bigg] 
		=
		0,
	\end{equation}
	and upon using this result we find that
	\begin{equation}
		T_2
		=
		- \bigg[ \mu \bigg( 3 \frac{\partial^2 u_n}{\partial s \partial n} - \frac{\partial^2 u_t}{\partial n^2}\bigg) \bigg].
	\end{equation}
	Finally, to eliminate the mixed partial derivative of $u_n$, we employ the continuity equation \eqref{eq:contEq}. Differentiating the expression for the divergence \eqref{eq:snDivergence} with respect to $s$ and setting $n = 0$ shows that 
	\begin{equation}
		\frac{\partial^2 u_n}{\partial s \partial n}
		=
		- \frac{\partial^2 u_t}{\partial s^2}
	\end{equation}
	at the interface. Hence, 
	\begin{equation}\label{eq:T2}
		T_2
		=
		\bigg[ \mu \bigg( 3 \frac{\partial^2 u_t}{\partial s^2} + \frac{\partial^2 u_t}{\partial n^2}\bigg) \bigg].
	\end{equation}
	To calculate the third term, $T_3$, we use the fact that the material derivative is given by
	\begin{equation}\label{eq:materialDeriv}
		\frac{\Diff \bm{u}}{\Diff t}
		=
		\frac{\partial \bm{u}}{\partial t}
		+ 
		\bigg( 
		u_t \frac{\partial u_t}{\partial s} 
		+
		u_n \frac{\partial u_t}{\partial n}
		-
		\kappa_{\text{int}} u_n u_t \bigg) \bm{\hat{t}}_{\text{int}}
		+
		\bigg( 
		u_t \frac{\partial u_n}{\partial s}
		+ 
		u_n \frac{\partial u_n}{\partial n}
		+ 
		\kappa_{\text{int}} u_t^2
		\bigg) \bm{\hat{n}}_{\text{int}}
	\end{equation}
	in $(s,n)$-coordinates. Since we assume the normal velocity to be zero at the interface, this relation implies that
	\begin{equation}\label{eq:T3}
		T_3
		=
		[\rho] \bigg( \frac{\partial u_t}{\partial t} + u_t \frac{\partial u_t}{\partial s} \bigg)
	\end{equation}
	when combined with the fact that the velocity is continuous at the interface. Inserting the expressions \eqref{eq:T1}, \eqref{eq:T2} and \eqref{eq:T3} for $T_1$, $T_2$ and $T_3$ into \eqref{eq:phiEq1} we find that $\phi$ must satisfy
	\begin{equation}\label{eq:phiEqFinal}
		\gamma \frac{\diff^2 \phi}{\diff s^2}
		=
		[\rho] g \sin(\phi)
		+ 
		\bigg[ \mu \bigg( 3 \frac{\partial^2 u_t}{\partial s^2} + \frac{\partial^2 u_t}{\partial n^2} \bigg) \bigg]
		-
		[\rho] \bigg( \frac{\partial u_t}{\partial t} + u_t \frac{\partial u_t}{\partial s} \bigg),
	\end{equation}
	which is the final equation for the shape of the interface. 
	
	We first note that this equation is in agreement with the fact that the interface is circular when surface tension is much larger than both gravity and viscosity. Upon non-dimensionalization, the terms on the right hand side are proportional to the Bond number ($\text{Bo}$), the capillary number ($\text{Ca}$) and the product of the capillary number and the Reynolds number, respectively. Hence, when $\text{Bo}$ and $\text{Ca}$ both become small, the right hand side becomes small, and the curvature must therefore become constant, as implied by \eqref{eq:phiDiff}.

	The effect of gravity enters \eqref{eq:phiEqFinal} through the first term. Since this term is proportional to the density difference, interface geometry is only affected by gravity if the two fluids are not equally dense. The same is true for the term containing the local and advective accelerations. Viscous effects, on the other hand, contribute to the interface shape through the second term, which involves the second derivatives of the tangential velocity. Making use of the fact that $u_t$ is continuous across the interface, it is instructive to rewrite it as
	 	\begin{equation}\label{eq:viscousTerm}
	 	\bigg[ \mu \bigg( 3 \frac{\partial^2 u_t}{\partial s^2} + \frac{\partial^2 u_t}{\partial n^2} \bigg) \bigg]
	 	=
	 	3 [\mu] \frac{\partial^2 u_t}{\partial s^2}
	 	+ 
	 	\bigg[ \mu \frac{\partial^2 u_t}{\partial n^2} \bigg].
	 \end{equation}
	 Hence, when $[\mu] = 0$ the first term vanishes. The second term, however, needs not to vanish, since there is no guarantee that $\partial^2 u_t/\partial n^2$ is continuous. Effects related to viscosity may therefore affect the interface geometry even in the case where the fluids are equally viscous. In this connection it is also interesting to note that if the flow varies substantially faster in the normal than the tangential direction of the interface,  the form of \eqref{eq:viscousTerm} suggests that the capillary number should be modified to
	 \begin{equation}
	 	\text{Ca}_\text{mod}
	 	= 
	 	\text{Ca} \times \bigg( \frac{l_s}{l_n} \bigg)^2.
	 \end{equation}
	 Here $l_s$ and $l_n$ are characteristic length scales of $u_t$ in the tangential and normal directions, respectively. Clarifying the relevance of this modification is a task for future research.	
	
	Finally, we find it worthwhile to emphasize that while we do not consider mixed-wet systems in this work, the equation \eqref{eq:phiEqFinal} may just as well be used for such systems. Relative to constant-wets systems, the only change needed is to apply \eqref{eq:contactAngle} with different values of $\theta_0$ at the left and right obstacles.

	\section{Interface geometry in the absence of flow}\label{sec:noFlowCase}
\begin{figure}
		\centering
		\includegraphics[scale=0.45]{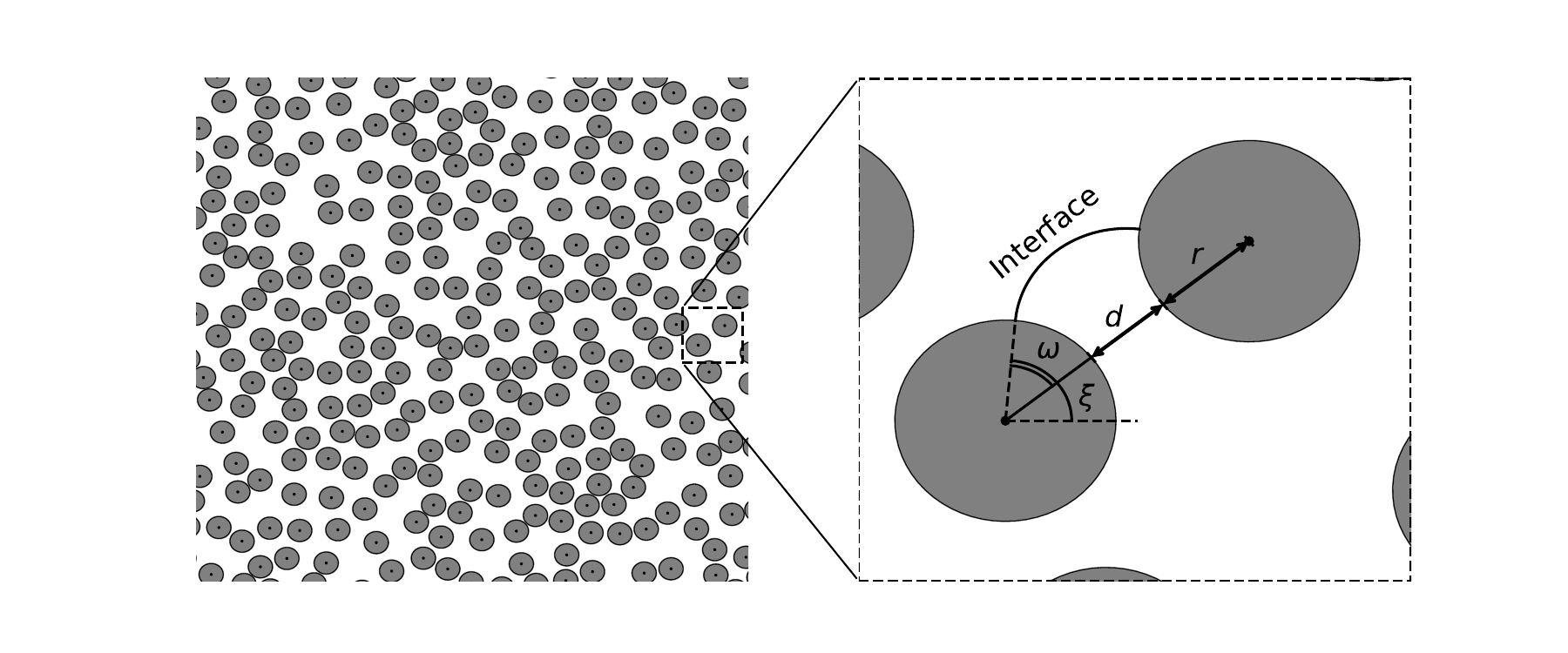}
		\caption{The definition of the notation used to describe a single pore opening. $r$ is the obstacle radius, $d$ is the width of the opening and $\xi$ is the angle between the $x$-axis and the line connecting the two obstacle centers. Finally, $\omega$ is the angle from the line connecting the two obstacle centers and the line from the lower obstacle center to the interface's lower contact point.}
		\label{fig:openingConfiguration}
	\end{figure}

	It follows directly from \eqref{eq:phiEqFinal} that
	\begin{equation}\label{eq:phiSimplified}
		\gamma \frac{\diff^2 \phi}{\diff s^2}
		=
		[\rho] g \sin(\phi),
	\end{equation}
	when the flow of the fluids can be neglected close to the interface. Quite conveniently, in this case, the shape of the interface can thus be computed without at the same time having to solve the Navier-Stokes and continuity equations. In this section, we study this particular special case, which we note is often encountered, for example when the interface is located on the stagnant part of an invasion front. In order to enable calculations, we consider the openings of the porous medium consisting of non-overlapping, cylindrical obstacles of radius $r$ shown in Figure \ref{fig:obstacleConfiguration}. The width, $d$, orientation $\xi$ and opening angle $\omega$ of a pore opening are defined in Figure \ref{fig:openingConfiguration}.

	We first study the properties of the interface inside a single opening as a function of these three parameters. Throughout this section we let the Bond number and the density ratio, $\rho_\text{in}/\rho_\text{out}$, take the values
	\begin{equation}\label{eq:ndParameters}
		\text{Bo} 
		\equiv
		\frac{\rho_\text{out} g r^2}{\gamma}
		=
		1
		\qquad
		\qquad
		\text{and}
		\qquad
		\qquad
		\frac{\rho_\text{in}}{\rho_\text{out}} = 10^{-3},
	\end{equation}
	corresponding, for example, to air and water moving through coarse grained sand. In the following we shall refer to the solution of \eqref{eq:phiSimplified} as the ``exact interface'', and in all cases we let the heavy fluid lie on the lower side of the interface. We show how the exact interface differs from the circular approximation, and we quantify the exact interface's ability to sustain a given pressure difference by carrying out a detailed stability analysis. At the point of instability, it turns out that the curvature--and therefore pressure difference--that can be sustained by the exact interface is often substantially smaller than that predicted by the circular approximation. We conclude this section by showing how this affects the distribution of the exact interface's curvature at the point of instability and use our results to unify two seemingly different mean field theories for the largest possible size below which trapped fluid clusters are stable.

	\subsection{The shape of the exact interface}
	Before computing the solution to \eqref{eq:phiSimplified}, it is of value to realize that the equation is of the same form as the equation describing the motion of a simple mechanical pendulum. As a consequence, the exact interface takes the shape of a so-called elastic curve. While this result (albeit in a different form) can in fact be traced back all the way to the work of \cite{Maxwell1875} (see the second paragraph on his page 570), it appears not to have been known within the field of porous media flow. Using the pendulum analogy, in which arclength corresponds to time and curvature corresponds to angular velocity, we can immediately deduce some important properties of this curve. First of all, the curvature will not be constant along the interface. Moreover, since the curvature is generally positive, its minimum value will be found at one of the points of contact with the solid obstacles. This property is, however, only true, if the wetting properties of the two obstacles are the same.

	As is well known, the solution to \eqref{eq:phiSimplified} can be expressed in terms of the Jacobi elliptic function. Enforcing the correct contact angle, however, cannot be done analytically and requires numerical computation. For simplicity, we have therefore chosen to compute the exact interfaces fully numerically without employing the solution based on special functions. A detailed description of our method for computing the exact interfaces is given in Appendix \ref{app:computeInterface}. Here we note that this method assumes the curvature at the left contact point to be non-negative, and that for wide openings there indeed exist interfaces whose curvature is negative at the left endpoint even when the contact angle is the same everywhere. In the following, we will, however, neglect this fact, as it does not affect our conclusions in any significant way.

\begin{figure}
		\centering
		\includegraphics[scale=0.6]{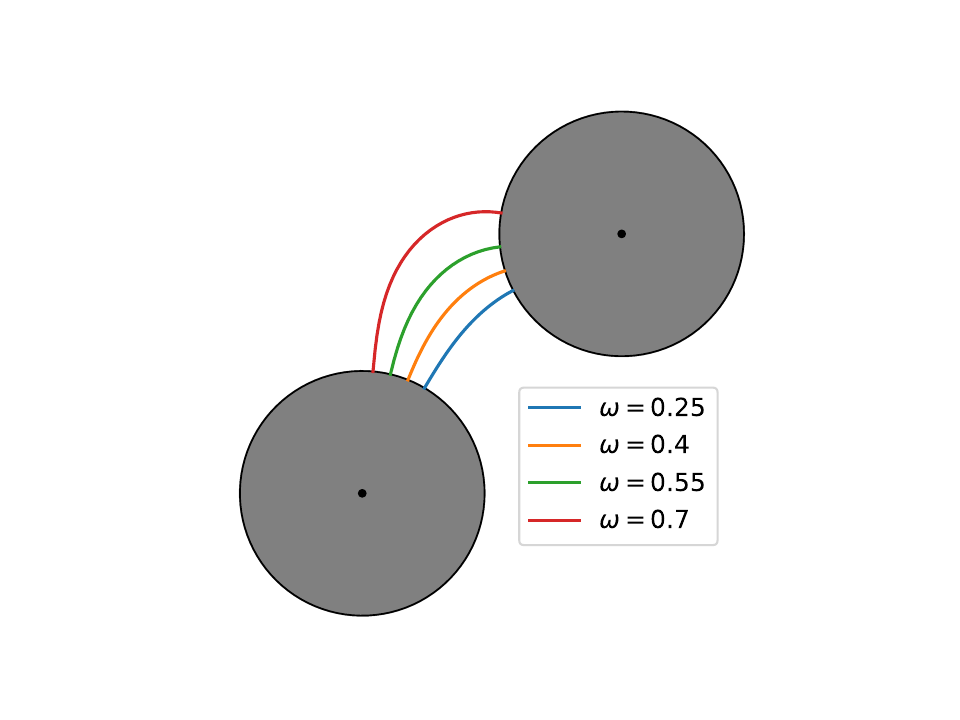}
		\caption{The exact interface for $d/r = 1$, $\xi = \pi/4$ and different values of $\omega$.}
		\label{fig:interfaceVsOmega}
	\end{figure}

\begin{figure}
		\centering
		\includegraphics[scale=0.7]{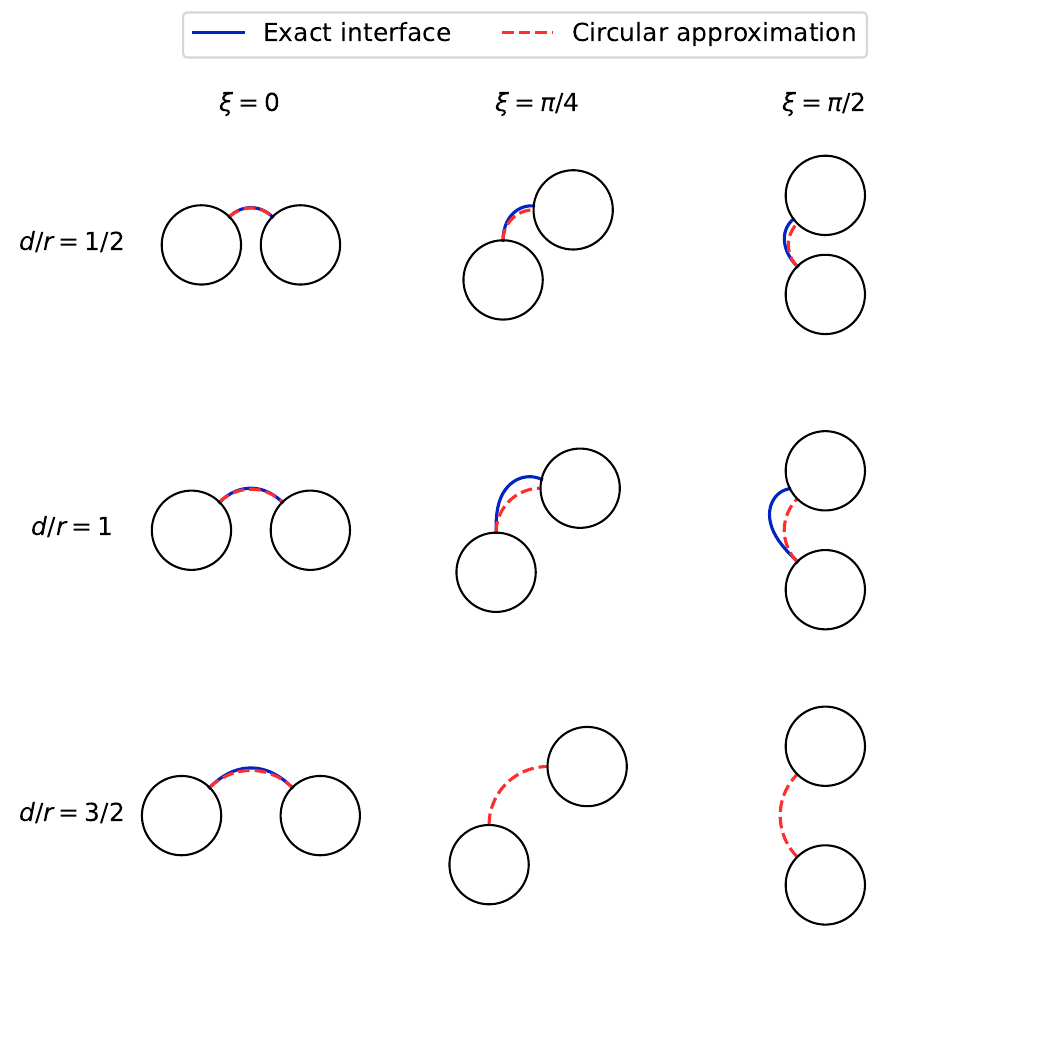}
		\caption{The exact interface compared to the circular approximation for different values of the obstacle distance, $d/r$, and the orientation angle, $\xi$, of the opening. All exact interfaces have been computed with the opening angle $\omega = \pi/4$. The exact interface is not shown for $d/r = 3/2$ and $\xi \ge \pi/4$, because it does not exist for these parameter values.}
		\label{fig:exactVsCircularInterface}
	\end{figure}

\begin{figure}
		\centering
		\includegraphics[scale=0.6]{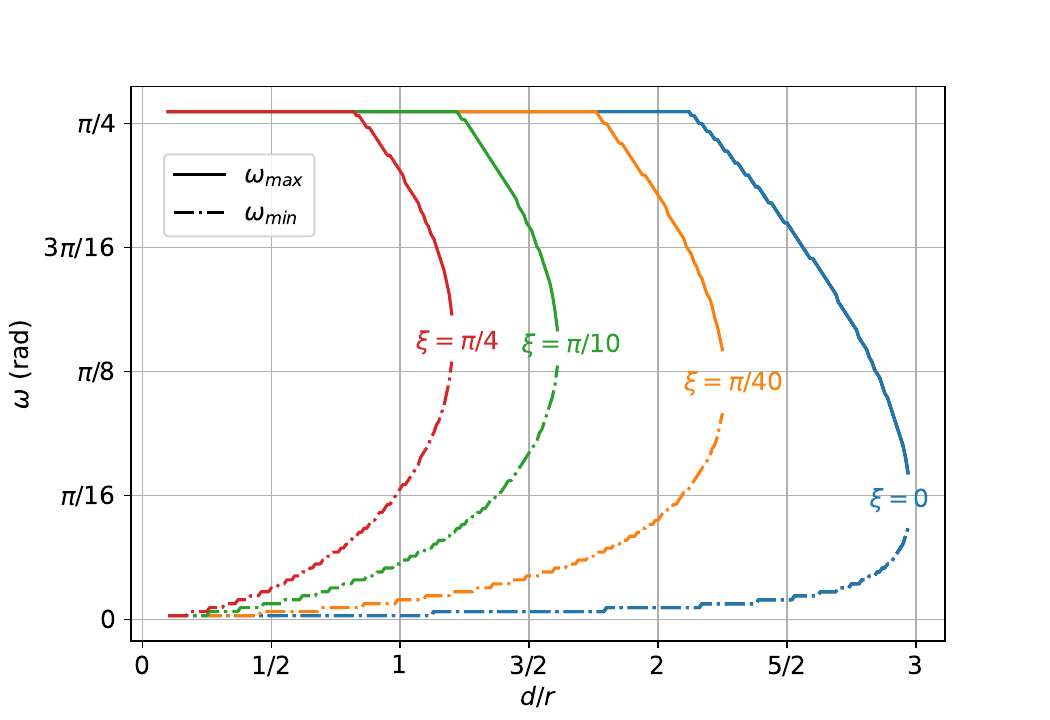}
		\caption{The minimum and maximum values of $\omega$ for which the exact interface exists as a function of $d/r$ for different values of $\xi$. The value of $d$ where the minimum and maximum curves become vertical and intersect is the largest possible opening width for a particular value of $\xi$; beyond this width, the exact interface does not exist. The curves for $\omega_\text{max}$ are capped due to the assumption that the left-end curvature is positive (see Appendix \ref{app:computeInterface}).}
		\label{fig:validOmegaVsd}
	\end{figure}

	Now, the shape of the exact interface is highly dependent on the parameters $d$, $\xi$ and $\omega$. For fixed values of the former two, Figure \ref{fig:interfaceVsOmega} shows how the interface changes as $\omega$ increases. Clearly, the further the interface is pushed through the opening, the less circular the interface becomes. Next, we compare the exact interface to the circular approximation in Figure \ref{fig:exactVsCircularInterface} for different values of the opening width and orientation for the fixed opening angle $\omega = \pi/4$.	With the heavy fluid being assumed to lie on the lower side of the interface, the two-obstacle configuration becomes left-right symmetric. Therefore, only the interval $0 \le \xi \le \pi/2$ is considered. From the figure it is clear that when $\xi = 0$, that is, when the opening is orthogonal to the direction of the gravitational acceleration, the exact interface is very nearly the same as the circular approximation, even when the opening is quite wide. This is interesting when recalling that the circular approximation corresponds to the solution of \eqref{eq:phiSimplified} with the right hand side set to zero. In contrast, the exact right hand side is indeed very close to unity upon non-dimensionalization, and we therefore conclude that the shape of the interface is mainly determined by the endpoint conditions for this case. For $\xi > 0$, Figure \ref{fig:exactVsCircularInterface} shows that the exact interface differs from the circular approximation. The deviation increases with both the width and the orientation angle, making the non-constant curvature of the interface clear. Figure \ref{fig:exactVsCircularInterface} also illustrates the fact that the exact interface does not exist for all combinations of $d$, $\xi$ and $\omega$. Generally, the larger these parameters are, the less likely it is that the interface exists. To make this more precise, Figure \ref{fig:validOmegaVsd} shows the minimum and maximum values of $\omega$ for which the interface exists as a function of the opening width. For example, if the orientation angle is $\xi = \pi/4$ the exact interface exists only as long as the opening is narrower than about $1.25 r$. In contrast, the circular approximation exists for all orientations and widths.

	\subsection{An eigenvalue problem for analyzing the stability of the exact interface}\label{subsec:eigenvalueProblem}
	We now turn our attention to the stability of the exact interface. To that end, we let the subscript ``0'' signify a quantity of the undisturbed base state such that $\bm{r}_{\text{int},0}$ is the solution to \eqref{eq:phiSimplified}, while $p_0$ are $\bm{u}_0$ are the pressure and velocity fields leading to this shape of the interface. We recall that $p_0$ is hydrostatic in either fluid and that the velocity is everywhere zero. How does the system react to small perturbations of the interface, pressure and velocity? To answer this question, we start by making two simplifying assumptions. First of all, because the in-side is taken to be a thousand times lighter than the out-side, we neglect the contribution from the in-side altogether. This makes the formulation quite a lot simpler. At the same time, it substantially relaxes the need to run numerical computations with an extremely fine resolution. Secondly, we restrict our attention to irrotational disturbances, such that the perturbation of the velocity field can be described as the gradient of the potential $\Phi$, say. While this is not a problem in the bulk of the fluid, we acknowledge that the assumption disregards the fact that the fluid should not slip on the obstacles at distances of order $r$ away from the contact points. On the other hand, the assumption does allow for slip at the contact points, which is indeed very important for the motion of the interface. We return to this discussion of validity in the forthcoming Section \ref{subsec:modeCharateristics}.

	For now, we look for solutions to the governing equations of the form
	\begin{equation}\label{eq:perturbationExpansion}
		\left\{ 
		\begin{aligned} 
			& \bm{u}  = \nabla \Phi,\\ 
			& p       = p_0 + p_1,\\ 
			& \bm{r}_{\text{int}}  = \bm{r}_{\text{int},0} + \eta \bm{\hat{n}}_{\text{int},0} + \chi \bm{\hat{t}}_{\text{int},0},
		\end{aligned} 
		\right. 
	\end{equation}
	to first order in the small quantities $\Phi$, $p_1$, $\eta$ and $\chi$. The variables $\eta$ and $\chi$ are the normal and tangential perturbations of the interface, respectively. The latter is introduced, because tangential movement at the points of contact with the solid is generally necessary to ensure that the contact angle stays constant when the interface moves; away from the contact points, $\chi$, merely acts as a reparameterization of the interface curve. As is usual for a first-order analysis, we take the time dependence of all the small quantities to be given by $\exp(\nu t)$ such that perturbations with $\Re (\nu) > 0$ are unstable. Inserting the expansion \eqref{eq:perturbationExpansion} into the governing equations and keeping only terms to first order in the small quantities then leads to the eigenvalue problem
	\begin{subequations}\label{eq:fullEigenvalueProblem}
		\begin{equation}\label{eq:laplaceEq}
			\nabla^2 \Phi = 0,
		\end{equation}
		\begin{equation}\label{eq:kinematicCondition}
			\nu \eta 
			= 
			\frac{\partial \Phi}{\partial n} \bigg|_{\bm{r}_{\text{int}, 0}},
		\end{equation}
		\begin{equation}\label{eq:dynamicCondition}
			\nu \rho_{\text{out}} \Phi|_{\bm{r}_{\text{int}, 0}}
			= 
			- 
			\gamma \bigg( \frac{\partial^2 \eta}{\partial s^2} + \kappa_{\text{int}, 0}^2 \eta \bigg)
			+
			\rho_\text{out} g \eta (\bm{\hat{y}} \cdot   \bm{\hat{n}}_{\text{int},0} ).
		\end{equation}
	\end{subequations}
	Here, the Laplace equation \eqref{eq:laplaceEq} implies conservation of mass, while the kinematic condition \eqref{eq:kinematicCondition} corresponds to the normal velocity of the interface being everywhere equal to the fluid velocity normal to the interface. The relation \eqref{eq:dynamicCondition} is implied by \eqref{eq:normalStressBalance} and ensures balance of normal stresses at the interface. These equations should be solved in conjunction with suitable boundary conditions for $\eta$ and $\Phi$. We require the contact angle to stay constant as the interface moves, and this yields the following endpoint condition for the normal displacement:
	\begin{equation}\label{eq:etaEndPointCondition}
		\frac{\partial \eta}{\partial s}
		= 
		\Bigg(
		\kappa_{\text{int}, 0} \frac{\bm{\hat{n}}_{\text{int}, 0} \cdot \bm{\hat{n}}_{\text{sol}, 0}}{\bm{\hat{t}}_{\text{int}, 0} \cdot \bm{\hat{n}}_{\text{sol}, 0}} \\
		+ \kappa_{\text{sol}, 0} 
		\bigg(
		\frac{(\bm{\hat{n}}_{\text{int}, 0} \cdot \bm{\hat{n}}_{\text{sol}, 0}) (\bm{\hat{t}}_{\text{int}, 0} \cdot \bm{\hat{t}}_{\text{sol}, 0})}{ (\bm{\hat{n}}_{\text{int}, 0} \cdot \bm{\hat{t}}_{\text{sol}, 0})}
		-
		(\bm{\hat{t}}_{\text{int}, 0} \cdot \bm{\hat{n}}_{\text{sol}, 0})
		\bigg)
		\Bigg) \eta.
	\end{equation}
	In this equation, the subscript ``sol'' signifies a quantity of the solid obstacle. The boundary conditions for $\Phi$ are most naturally presented together with the domain, on which $\Phi$ is defined, and we therefore defer them to Section \ref{subsec:numericalSolutionOfEigenvalueProblem}, where we also outline our strategy for solving the eigenvalue problem. For completeness, we, however, first derive the relations \eqref{eq:kinematicCondition}, \eqref{eq:dynamicCondition} and \eqref{eq:etaEndPointCondition}. The Laplace equation \eqref{eq:laplaceEq} follows trivially from the continuity equation and needs no further explanation.

	\subsubsection{Tangents, normals and curvature of the perturbed interface}
	Deriving the eigenvalue problem requires expressions for the tangent and normal vectors  $\bm{\hat{t}}_\text{int}$ and $\bm{\hat{n}}_\text{int}$ as well as the curvature, $\kappa_\text{int}$, of the perturbed interface. These quantities can be calculated using the definitions in Section \ref{subsec:curvilinearCoordinates}, but some care is necessary, since the perturbed interface in \eqref{eq:perturbationExpansion} is parameterized in terms of the arclength, $s$, of the \textit{unperturbed} interface. For example, the tangent vector of the perturbed interface is not merely given by $\partial \bm{r}_\text{int} / \partial s$. Instead it is given by $\partial \bm{r}_\text{int} / \partial s_p$, where $s_p$ is the arclength parameter of the perturbed interface. This issue can be circumvented by utilizing the chain rule and the fact that
	\begin{equation}
		\frac{\diff s}{\diff s_p}
		= 
		\bigg| \frac{\partial \bm{r}_\text{int}}{\partial s}\bigg|^{-1}
		=
		1 + \kappa_{\text{int}, 0} \eta - \frac{\partial \chi}{\partial s}
	\end{equation}
	to first order in the small quantities. Using this result, and keeping only terms up to the first order, the tangent vector of the perturbed interface becomes
	\begin{equation}\label{eq:firstOrderTangent}
		\bm{\hat{t}}_{\text{int}}
		=
		\frac{\diff s}{\diff s_p} \frac{\partial \bm{r}_{\text{int}}}{\partial s}
		=
		\bm{\hat{t}}_{\text{int},0} + \bigg( \frac{\partial \eta}{\partial s} + \kappa_{\text{int},0} \chi \bigg) \bm{\hat{n}}_{\text{int},0},
	\end{equation}
	while the normal vector is given by the expression
	\begin{equation}\label{eq:firstOrderTangent}
		\bm{\hat{n}}_{\text{int}}
		=
		\bm{\hat{t}}_\text{int} \times \bm{\hat{z}}
		=
		\bm{\hat{n}}_{\text{int},0} - \bigg( \frac{\partial \eta}{\partial s} + \kappa_{\text{int},0} \chi \bigg) \bm{\hat{t}}_{\text{int},0}.
	\end{equation}
	To the same order of approximation, the expression for the curvature of the perturbed interface reads
	\begin{equation}\label{eq:firstOrderCurvature}
		\kappa_{\text{int}} 
		=
		\frac{\partial \bm{\hat{t}}_{\text{int}}}{\partial s_p} \cdot \bm{\hat{n}}_\text{int}
		=
		\kappa_{\text{int},0} + \bigg( \frac{\partial^2 \eta}{\partial s^2} + \kappa_{\text{int},0}^2 \eta + \frac{\partial \kappa_{\text{int},0}}{\partial s} \chi \bigg).
	\end{equation}

	\subsubsection{Kinematic condition at the interface}
	At the interface, the velocity of the fluid normal to the interface must equal the normal velocity of the interface itself. To first order, the former of these quantities is given by the expression
	\begin{equation}
		(\nabla \Phi)|_{\bm{r}_{\text{int}}} \cdot \bm{\hat{n}}_{\text{int}} 
		=
		\frac{\partial \Phi}{\partial n} \bigg|_{\bm{r}_{\text{int},0}},
	\end{equation}
	while the latter is given by
	\begin{equation}
		\frac{\partial \bm{r}_{\text{int}}}{\partial t} \cdot \bm{\hat{n}}_{\text{int}}
		=
		\frac{\partial \eta}{\partial t}.
	\end{equation}
	The relation \eqref{eq:kinematicCondition} then follows by equating these two expressions and making use of the assumed time dependence of the perturbation quantities.

	\subsubsection{Normal stress balance at the interface}\label{subsubsec:normalStressBalanace}
	Under the assumptions that viscous effects can be neglected and that the in-side does not contribute to the dynamics of the system, the normal stress balance \eqref{eq:normalStressBalance} reduces to the relation
	\begin{equation}
		\gamma \kappa_\text{int}
		=
		p_\text{out}|_{\bm{r}_\text{int}}.
	\end{equation}
	Making use of the expression \eqref{eq:firstOrderCurvature} and Taylor expanding the pressure around the unperturbed interface to first order turns this relation into
	\begin{equation}\label{eq:firstOrderNormalStress1}
		\gamma \bigg( \frac{\partial^2 \eta}{\partial s^2} + \kappa_{\text{int}, 0}^2 \eta + \frac{\partial \kappa_{\text{int}, 0}}{\partial s} \chi \bigg)
		=
		\rho_\text{out} g \bm{\hat{y}} \cdot \bigg( \eta \bm{\hat{n}}_{\text{int},0} + \chi \bm{\hat{t}}_{\text{int},0} \bigg)
		+ p_1|_{\bm{r}_{\text{int}, 0}}.
	\end{equation}
	To arrive at this relation, we have made use of the fact that $\gamma \kappa_{\text{int}, 0} = p_0|_{\bm{r}_{\text{int}, 0}}$ by construction of the exact interface as well as the fact that the pressure of the unperturbed state is hydrostatic, such that $\nabla p_0 = \rho_\text{out} g \bm{\hat{y}}$. To simplify this equation, we first note that, since the surface tension does not vary along the interface, we have
	\begin{equation}\label{eq:dkappads}
		\gamma \frac{\partial \kappa_{\text{int}, 0}}{\partial s}
		=
		\frac{\partial}{\partial s} \big( \gamma \kappa_{\text{int}, 0}\big)
		=
		\frac{\partial}{\partial s} \big( p_0 |_{\bm{r}_{\text{int}, 0}}\big)
		=
		\rho_\text{out} g \bm{\hat{y}} \cdot \bm{\hat{t}}_{\text{int}, 0}.
	\end{equation}
	As a consequence, the two terms in \eqref{eq:firstOrderNormalStress1} proportional to $\chi$ cancel. Moreover, we can express $p_1|_{\bm{r}_{\text{int},0}}$ in terms of the velocity potential by making use of the first-order momentum equation. This equation reads
	\begin{equation}\label{eq:firstOrderMomentumEq1}
		\rho_\text{out} \frac{\partial \bm{u}_1}{\partial t}
		= 
		- \nabla p_1,
	\end{equation}
	and upon using the assumed time dependence of the perturbation quantities and integrating in space, it turns into
	\begin{equation}\label{eq:firstOrderMomentumEq2}
		\nu \rho_\text{out} \Phi
		= 
		- p_1 + C,
	\end{equation}
	where $C$ is a constant. As will be explained in greater detail in Section \ref{subsec:numericalSolutionOfEigenvalueProblem} we choose $\Phi = p_1 = 0$ at a fixed point in the fluid domain. As a consequence, we have $C = 0$, and inserting \eqref{eq:firstOrderMomentumEq2} into \eqref{eq:firstOrderNormalStress1} and canceling the $\chi$-terms therefore yields the condition \eqref{eq:dynamicCondition}.

	\subsubsection{Constant contact angle condition at the contact points}\label{subsubsec:constantContactAngle}
	At the points where the interface meets the solid, we require that the perturbation does not change the contact angle, $\theta_0$. By definition we have
	\begin{equation}\label{eq:cosTheta0Def}
		\cos(\theta_0)
		=
		\bm{\hat{t}}_{\text{int}} \cdot \bm{\hat{t}}_{\text{sol}},
	\end{equation}
	where $\bm{\hat{t}}_{\text{sol}}$ is the tangent vector of the solid at the point where the perturbed interface touches the solid. To first order in the small quantities, the perturbation results in the interface being displaced the distance
	\begin{equation}
		\eta (\bm{\hat{t}}_{\text{sol}, 0} \cdot \bm{\hat{n}}_{\text{int}, 0} ) + \chi ( \bm{\hat{t}}_{\text{sol}, 0} \cdot \bm{\hat{t}}_{\text{int}, 0} ) 
	\end{equation}
	in the tangential direction along the solid. A first-order Taylor expansion therefore leads to the relation
	\begin{equation}\label{eq:firstOrderSolTangent}
		\bm{\hat{t}}_{\text{sol}}
		=
		\bm{\hat{t}}_{\text{sol}, 0}
		+
		\kappa_{\text{sol}, 0} \Big( \eta (\bm{\hat{t}}_{\text{sol}, 0} \cdot \bm{\hat{n}}_{\text{int}, 0} ) + \chi ( \bm{\hat{t}}_{\text{sol}, 0} \cdot \bm{\hat{t}}_{\text{int}, 0} ) \Big) \bm{\hat{n}}_{\text{sol}, 0}. 
	\end{equation}
	Here $\kappa_{\text{sol}, 0}$ is the curvature of the solid at the unperturbed contact point, defined through a relation completely analogous to \eqref{eq:curvatureDef}. In the normal direction of the solid, the interface perturbation leads to the first-order displacement 
	\begin{equation}
		\eta (\bm{\hat{n}}_{\text{sol}, 0} \cdot \bm{\hat{n}}_{\text{int}, 0} ) + \chi ( \bm{\hat{n}}_{\text{sol}, 0} \cdot \bm{\hat{t}}_{\text{int}, 0} ).
	\end{equation}
	Requiring this expression to vanish yields the expression 
	\begin{equation}\label{eq:chiEndpointCondition}
		\chi 
		= 
		- 
		\frac{\bm{\hat{n}}_{\text{int}, 0} \cdot \bm{\hat{n}}_{\text{sol}, 0}}{\bm{\hat{t}}_{\text{int}, 0} \cdot \bm{\hat{n}}_{\text{sol}, 0}}
		\eta
	\end{equation}
	for the tangential displacement $\chi$ at the contact points. Hence, once the eigenvalue problem has been solved, we may calculate the endpoint values for $\chi$ from this relation. In between the contact points there are no restrictions on $\chi$, and this is the explanation for the fact that $\chi$ does not enter the eigenvalue problem \eqref{eq:fullEigenvalueProblem}. It now follows from inserting \eqref{eq:chiEndpointCondition} into \eqref{eq:firstOrderTangent} and \eqref{eq:firstOrderSolTangent} that
	\begin{equation}
		\bm{\hat{t}}_{\text{int}}
		=
		\bm{\hat{t}}_{\text{int}, 0} 
		+
		\bigg( 
		\frac{\partial \eta}{\partial s}
		-
		\kappa_{\text{int}, 0} \frac{\bm{\hat{n}}_{\text{int}, 0} \cdot \bm{\hat{n}}_{\text{sol}, 0}}{\bm{\hat{t}}_{\text{int}, 0} \cdot \bm{\hat{n}}_{\text{sol}, 0}}
		\eta
		\bigg)
		\bm{\hat{n}}_{\text{int}, 0}  
	\end{equation}
	and
	\begin{equation}
		\bm{\hat{t}}_{\text{sol}}
		=
		\bm{\hat{t}}_{\text{sol}, 0}
		+
		\kappa_{\text{sol}, 0} 
		\bigg( 
		(\bm{\hat{t}}_{\text{sol}, 0} \cdot \bm{\hat{n}}_{\text{int}, 0} ) - 
		\frac{(\bm{\hat{n}}_{\text{int}, 0} \cdot \bm{\hat{n}}_{\text{sol}, 0}) ( \bm{\hat{t}}_{\text{sol}, 0} \cdot \bm{\hat{t}}_{\text{int}, 0} )}{\bm{\hat{t}}_{\text{int}, 0} \cdot \bm{\hat{n}}_{\text{sol}, 0}} 
		\bigg) 
		\eta \bm{\hat{n}}_{\text{sol}, 0}.		
	\end{equation}
	Finally, the endpoint condition \eqref{eq:etaEndPointCondition} for the normal displacement then follows from inserting these expressions for the tangent vectors into the definition \eqref{eq:cosTheta0Def} and keeping terms up to first order in the small quantities.

	\subsection{Solving the eigenvalue problem \eqref{eq:fullEigenvalueProblem}}\label{subsec:numericalSolutionOfEigenvalueProblem}
\begin{figure}
		\centering
		\includegraphics[scale=0.5]{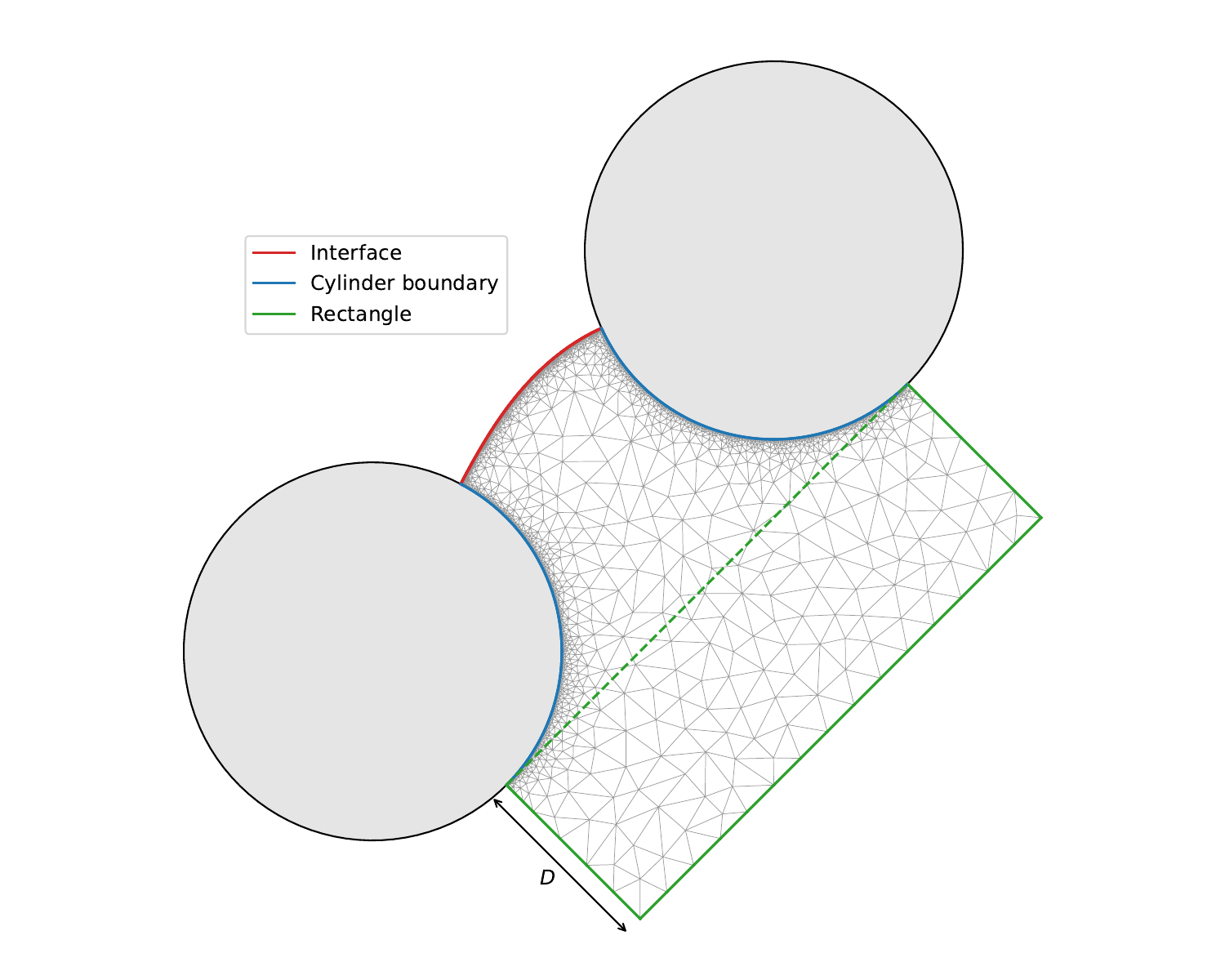}
		\caption{An example of the domain on which the velocity potential, $\Phi$, is defined. This particular example makes use of the parameters  $d/r = 1$, $\xi = \pi/4$, and $\omega \simeq 0.30$ as well as the depth $D/r = 1$. Also shown is the triangular mesh that we have used for our finite element computations. Close to the interface the mesh size is $r/500$, while it is $r/100$ along the solid obstacles; everywhere else the mesh size is at most $r/5$.}
		\label{fig:domainMesh}
	\end{figure}

	Solving the eigenvalue problem requires a domain for the Laplace equation \eqref{eq:laplaceEq} as well as boundary conditions for the potential $\Phi$. In this work we have chosen to use a domain bounded by the interface, the two solid obstacles and a rectangle of depth $D$ attached to the obstacles as shown in Figure \ref{fig:domainMesh}. Regarding the boundary conditions of $\Phi$, we require its normal derivative to vanish on the obstacles, corresponding to these being impermeable. In addition, we set $\Phi = 0$ on the sides of the rectangle. As we prove in Appendix \ref{app:stabilityCriteria}, this choice implies that the opening angle at which the interface becomes unstable is independent of $D$. Thus, only the value of $\nu$ depends on the chosen domain, and our forthcoming Figure \ref{fig:nuVsOmega} shows that this dependence is quite weak. As such, we believe that our choice of domain is not too restrictive on the generality of the results presented below. To ensure that $C = 0$ in \eqref{eq:firstOrderMomentumEq2} we let $p_1 = 0$ at the point of intersection between the left obstacle and the rectangle.

	With the Laplace problem properly defined, it remains for us to explain how we solve it. At first, we attempted an analytical solution, which, however, failed. It comes as no surprise that solutions whose wavelength is comparable in magnitude to the width of the opening cannot be found analytically; the complicated geometry of the domain, the breaking of symmetry by gravity and the varying curvature are just a few of the reasons for this. On the other hand, if solutions exist for which the variation takes place over lengths much shorter than the local radius of curvature, it should be possible to calculate these by hand. After all, if the solution's wave number is large relative to $\kappa_{\text{int}, 0}$, the eigenvalue problem \eqref{eq:fullEigenvalueProblem} locally reduces to the classical Rayleigh-Taylor (RT) problem (see \cite{Rayleigh1883} and \cite{Taylor1950}) with surface tension included and with effective gravitational acceleration $g_\text{eff} \equiv - g (\bm{\hat{y}} \cdot \bm{\hat{n}}_{\text{int}, 0})$. In the present setting, the solution of the RT problem yields the dispersion relation
	\begin{equation}\label{eq:RTdispersionRelation}
		\nu^2 
		= 
		g_\text{eff} k - \frac{\gamma k^3}{\rho_{\text{out}}},
	\end{equation}
	where $k$ is the wave number of the solution; see, e.g. equation (3), page 446 in the book by \cite{Lamb1895}. Evidently, the largest possible value of $k$ for which the solution is unstable is given by 
	\begin{equation}
		k_\text{max}
		=
		\bigg( \frac{\rho_{\text{out}} g_{\text{eff}}}{\gamma}\bigg)^{1/2}.
	\end{equation}
	Using $\omega = \pi/4$ as a representative value for the opening angle, we have found from numerical calculations that $k_\text{max}/\kappa_{\text{int}, 0} \lesssim 0.7, 0.8, 1.0, $ and $1.4$ across all values of $\xi$ when $d/r \le 0.5, 0.6, 0.7$ and $ 0.8$, respectively. As a consequence, the assumption that the wave number is much greater than the interface curvature is self-inconsistent. For wider openings, the interface turns out to be unstable before reaching $\omega = \pi/4$. We therefore conclude that the short-wave approach is fruitless for the present problem.

	Based on this discussion, numerical methods appear to be the only vehicle with which progress can be made. Fortunately, a myriad of suitable methods for the problem \eqref{eq:fullEigenvalueProblem} exists. In this work we have chosen to employ the finite element method, since it naturally handles the complicated geometry of the domain. In addition, the FEniCSx library (see, e.g., \cite{LoggEtAl2012} and \cite{BarattaEtAl2023}), which we have used, makes it easy to implement the method once the weak form of the problem has been derived. In order not to disturb the presentation too much, this form is derived in Appendix \ref{app:finiteElementFormulation}, where we also describe important implementation details. Here it suffices to note that we have used second-order basis functions for both $\eta$ and $\Phi$ as well as the mesh resolution described in Figure \ref{fig:domainMesh} for all our calculations. The meshes were generated using the mesh generator Triangle (see  \cite{Shewchuk1996}), and based on convergence tests, we have found the chosen mesh size to deliver results sufficiently accurate for the present purpose.

	\subsection{Characteristics of the unstable modes}\label{subsec:modeCharateristics}
\begin{figure}
		\centering
		\includegraphics[scale=0.7]{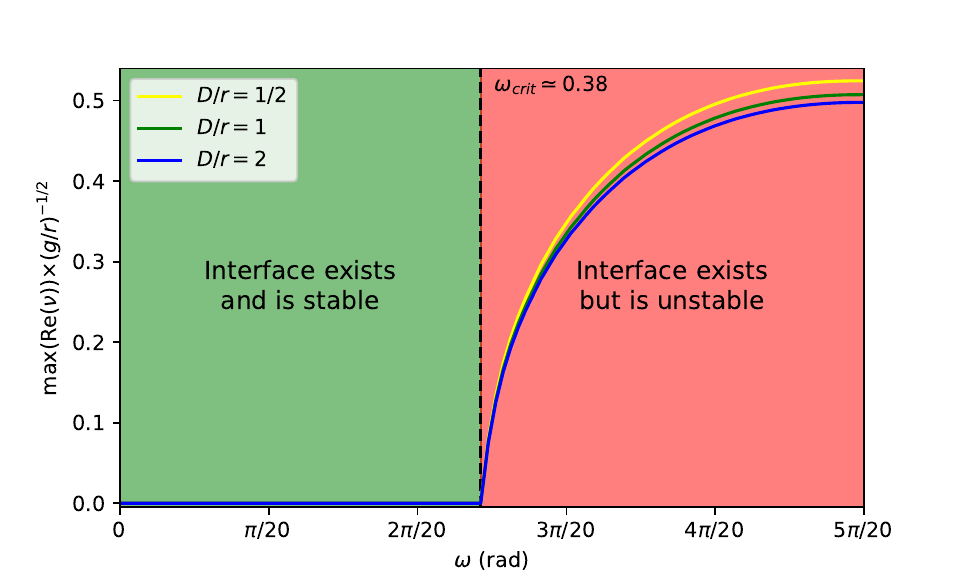}
		\caption{The maximum value of the real part of $\nu$ in units of $(g/r)^{1/2}$ as a function of $\omega$ for $d/r=1$ and $\xi = 0$ and different values of the rectangle depth, $D$. As indicated in the figure, the interface becomes unstable at the critical value of the opening angle $\omega_\text{crit} \simeq 0.38$.}
		\label{fig:nuVsOmega}
	\end{figure}

	For each combination of $d$ and $\xi$ for which an interface exists, there exists a critical opening angle, $\omega_{\text{crit}}$, say, such that the exact interface is stable to infinitesimal perturbations when $\omega < \omega_{\text{crit}}$ and unstable when $\omega > \omega_{\text{crit}}$. In the former case, the maximum value of $\Re (\nu)$ among all solutions to \eqref{eq:fullEigenvalueProblem} is at most $0$, meaning that no perturbation will grow in time. In contrast, for $\omega > \omega_{\text{crit}}$, there always exists a solution which has $\Re(\nu) > 0$ such that the interface is then unstable. An example of this behavior is given in Figure \ref{fig:nuVsOmega} for the case $d/r = 1$ and $\xi = 0$, showing that the interface (in this case) is stable for $\omega < \omega_{\text{crit}} \simeq 0.38$, independent of the rectangle depth, $D$.

	It turns out that there is a simple, physical interpretation of the critical angle. Integrating \eqref{eq:dkappads} with respect to the arclength shows that
	\begin{equation}\label{eq:kappaVsArclength}
		\gamma \kappa_{\text{int}, 0}
		=
		\rho_{\text{out}} g \bm{\hat{y}} \cdot \bm{r}_{\text{int}, 0}
		+
		P,
	\end{equation}
	where $P$ is constant along a specific interface but varies with the opening angle. Evaluating this relation at the left contact point gives
	\begin{equation}\label{eq:PDef}
		P(\omega) = \gamma \kappa_L(\omega) - \rho_{\text{out}} g r \sin(\xi + \omega),
	\end{equation}
	in which $\kappa_L \equiv \kappa_{\text{int}, 0}(s=0)$. As such, when $\omega$ changes, the corresponding change in $P$ can be thought of as the increase of the interface's strength relative to the additional gravitational weight the interface has to sustain at the new position. Based on this, one may guess that $\omega_\text{crit}$ is the smallest opening angle for which $\diff P / \diff \omega = 0$, and this turns out to be correct. A proof of this fact is given in Appendix \ref{app:stabilityCriteria}, and we note that this also explains why $\omega_{\text{crit}}$ is independent of $D$, as stated previously. In addition, it supports our assumption of the flow being described by a potential, because the point of instability does not depend on the velocity field.

	As can be seen in Figure \ref{fig:nuVsOmega}, the eigenvalue $\nu$ depends on $D$. The variation is, however, very slow, and changing $D$ by a factor $4$ (from $D/r = 1/2$ to $D/r = 2$) only leads to a 5\% decrease in $\nu$ at the opening angle $\omega = \pi/4$. As $\omega$ increases, $\nu$ generally stagnates, and this value may be used as a rough estimate for the initial time scale of the instability. Considering all possible combinations of $d/r = 0.1, 0.5, 1.0, 1.5$ with $\xi = 0, \pi/4, \pi/2$ we have found that $\nu$ approximately stagnates at $(0.5 \pm 0.1) (g/r)^{1/2}$, such that the time scale of the instability roughly lies between $1.7 (r/g)^{1/2}$ and $2.5 (r/g)^{1/2}$. Had viscosity been included in the analysis, we would expect the motion to be slightly damped and therefore that the time scale would be slightly longer.

	Figure \ref{fig:nuVsOmega} also suggests that first-order theory is sufficient to demonstrate that the interface is unstable for $\omega > \omega_{\text{crit}}$ in a fully nonlinear setting. To that end, suppose that the interface is pushed to an opening angle greater than the critical one. In that case, the first-order instability will set in and make the interface move outwards. Higher-order terms may, of course, stabilize the movement, but this can happen only after a finite displacement of the interface, since it requires the higher-order terms to be comparable in magnitude to the first-order terms. However, if the new state of the system does not involve a substantial flow, its stability is still governed by \eqref{eq:fullEigenvalueProblem}. Hence, even if the initial first-order instability is halted by higher-order effects, a new one will likely set in and generate another finite push. While not strictly guaranteed, this process is expected to continue until the interface collapses, meaning that higher-order effects cannot stabilize the interface.

\begin{figure}
		\centering
		\includegraphics[scale=0.4]{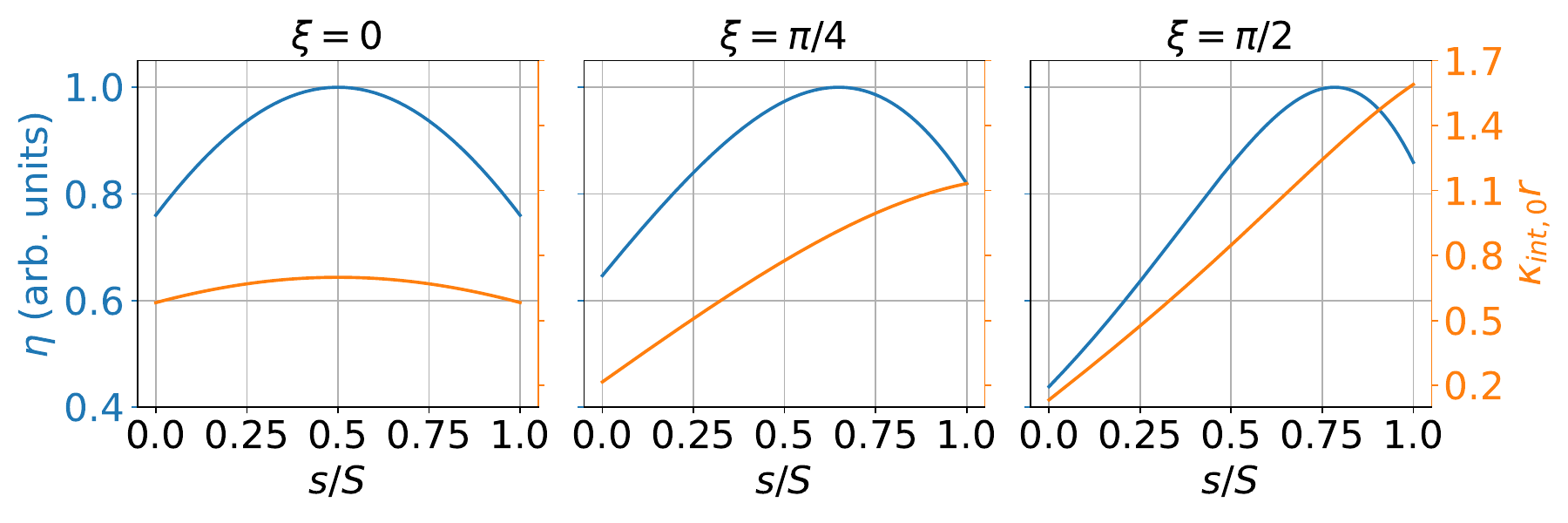}
		\caption{Blue curves: the normal displacement, $\eta$, of the dominant unstable mode as a function of the arclength normalized by the total length of the interface, $S$, for $d/r = 1$ and $\xi = 0, \pi/4$ and $\pi/2$ for the opening angle being just slightly larger than the critical angle, $\omega_{\text{crit}}$. In all cases the displacement has no imaginary part and has been normalized such that its largest value is exactly $1$. Orange curves: the curvature, $\kappa_{\text{int}, 0}$, of the unperturbed interface in units of $r^{-1}$. The scales of the vertical axes are the same for all three sub-figures, and the grid applies to the left vertical axes.}
		\label{fig:etaFirstUnstableMode}
	\end{figure}

	The shape of the normal displacement, $\eta$, of the dominant unstable mode at the critical opening angle is shown in Figure \ref{fig:etaFirstUnstableMode} together with the curvature of the unperturbed interface for $d/r = 1$ and $\xi = 0, \pi/4$ and $\pi/2$. While $\eta$ is symmetric around the interface center when $\xi = 0$, it is not symmetric when $\xi > 0$. This is expected due to the fixed direction of gravity. In addition, the variation of $\eta$ clearly takes place on the same scale as the interface, in agreement with our discussion above that no ``short-wave'' instabilities can exist. In fact, the magnitude of $\eta$ always stays roughly within a factor $2$, the greatest difference in magnitude occurring for the case $\xi = \pi/2$, meaning that the instability affects the entire interface at once; thus, on the scale of the opening, the instability is not a finger. Finally, a comment about the relation between the curvature, $\kappa_{\text{int}, 0}$,  of the unperturbed interface and $\eta$ is in place. As can be seen from the figure, the normal displacement generally achieves its maximum value somewhere between the interface center and the right contact point. In contrast, the curvature generally increases along the interface, and the largest normal displacement is hence found in a region where the curvature is relatively large. At first this result may seem counter-intuitive, as one would naturally expect $\eta$ to be largest when $\kappa_{\text{int}, 0}$ is smallest, because this is where the interface appears to be the weakest. The explanation for why this is not the case, is the fact that the unperturbed interface is the result of a hydrostatic equilibrium. Indeed, if corrected for the fact that interface elements need to carry more weight the higher up they are, the curvature is in fact constant along the interface. When viewed this way, it is clear that the interface is no weaker at the point of minimal curvature than anywhere else.

	\subsection{The sustainable pressure difference at the point of instability}\label{subsec:relativeOpeningStrength}
	It is of interest to quantify the pressure difference that the exact interface can sustain just before becoming unstable. When there is no flow, the pressure difference is proportional to the curvature, and it follows from the discussion above that the left-end curvature, $\kappa_L$, provides a measure for the curvature that the exact interface can sustain. In this section, we compare $\kappa_L$ to the to the curvature, $\kappa_\text{circ}$, that the circular approximation can sustain at its point of instability. An accurate expression for $\kappa_{\text{circ}}$ can be found by multiplying equation (5.3) of \cite{KlahnEtAl2026} by the Bond number. This yields 
	\begin{equation}\label{eq:kappaCirc}
		\kappa_{\text{circ}} 
		=
		\frac{2}{\Big( \big(d + 2 r \big)^2 - \big( 2 r \sin(\theta_0) \big)^2  \Big)^{1/2} - 2 r \cos(\theta_0)},
	\end{equation}
	and while this result is based on a small-$\text{Bo}$ assumption, it turns out to be very close to the numerically exact result for the circular approximation with $\text{Bo} = 1$; only in the region $(d/r, \, \xi) \gtrsim (1, \pi/3)$ does the exact curvature of the circular approximation differ from \eqref{eq:kappaCirc} by more than a few percent. As such, it is safe to claim that $\kappa_{\text{circ}}$ is independent of $\xi$.

\begin{figure}
		\centering
		\includegraphics[scale=0.7]{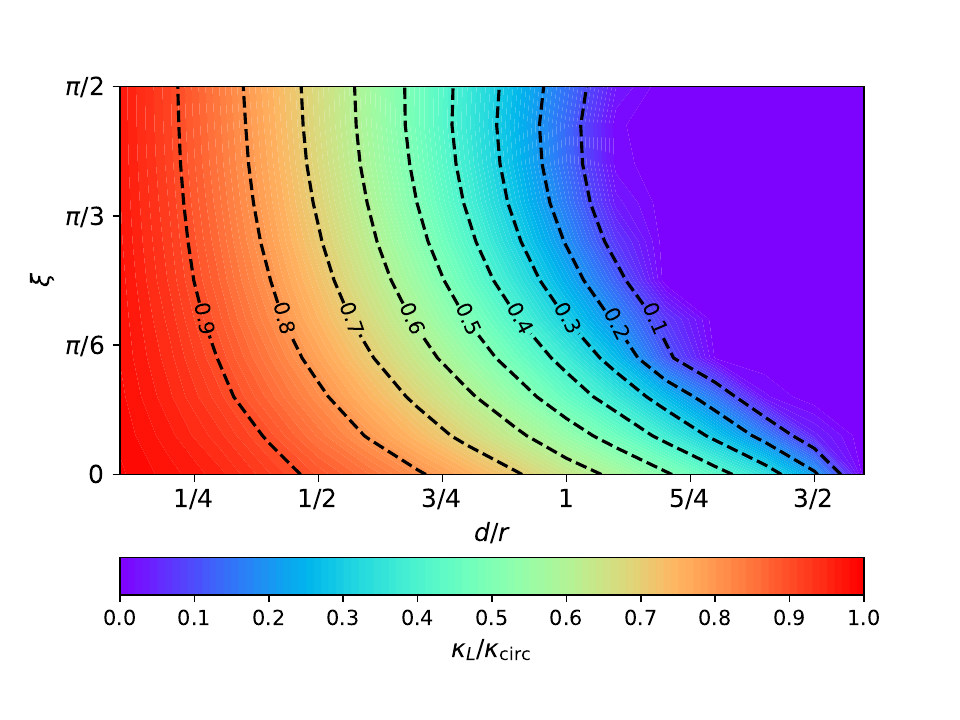}
		\caption{The ratio between the left-end curvature of the exact interface at the point of instability and the circular interface's curvature at its point of instability as given by \eqref{eq:kappaCirc}.}
		\label{fig:kappaMinRatio}
	\end{figure}

	Figure \ref{fig:kappaMinRatio} shows the ratio between the left-end curvature of the exact interface and the curvature of the circular approximation, both at their points of breaking. As a first observation we note that $\kappa_L$ is very nearly equal to $\kappa_{\text{circ}}$ when the opening width is small. When the width of the opening is not too small, say, larger than $r/2$, it can likewise be seen from Figure \ref{fig:kappaMinRatio} that the exact interface is always appreciably weaker than the circular approximation. This is true in particular when the opening is aligned with the direction of gravity, for as is clear from the figure, $\kappa_L/\kappa_{\text{circ}}$ decreases with $\xi$. In an invasion setting, the pressure required to advance the front through the pores is hence overestimated by the circular approximation. In the severest cases, the circular approximation overestimates the pressure difference that can be sustained just before breaking by more than an order of magnitude.

\begin{figure}
		\centering
		\includegraphics[scale=0.7]{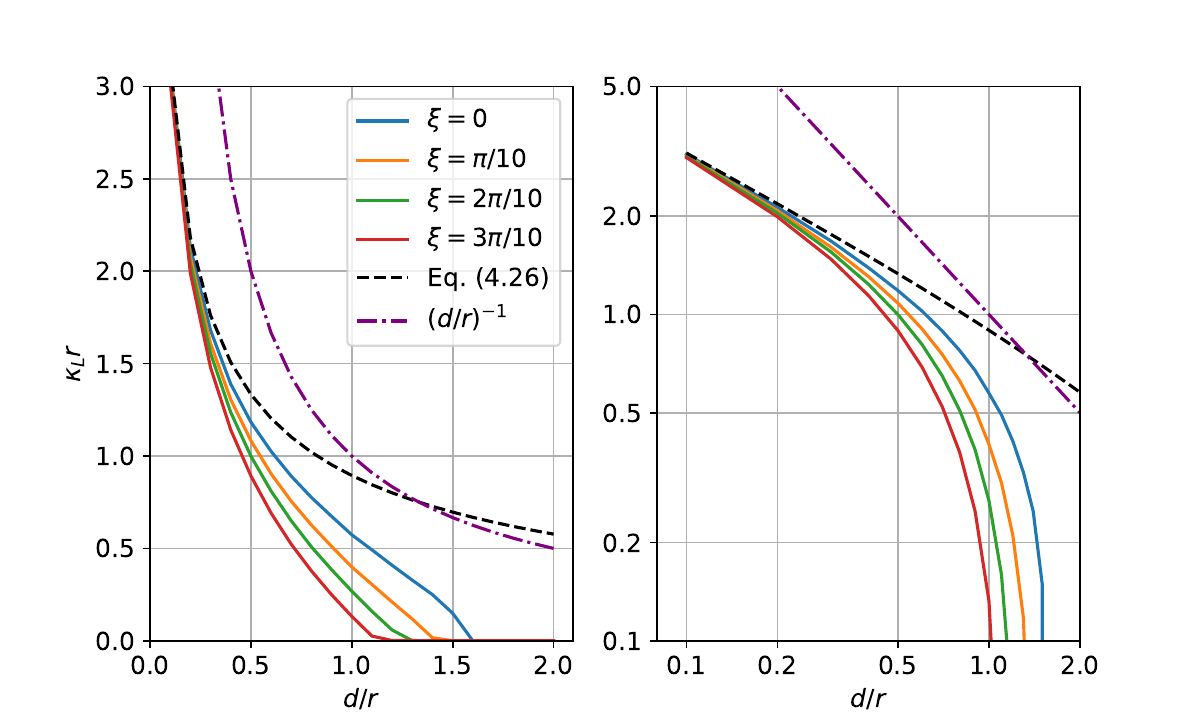}
		\caption{The left-end curvature of the exact interface at the point of instability as a function of the opening width, $d/r$, for different values of the orientation angle, $\xi$, on linear scales (left) and double-logarithmic scales (right). The legend applies to both figures.}
		\label{fig:kappaMinVsd}
	\end{figure}

	The left-end curvature of the exact interface is shown as a function of the opening width in Figure \ref{fig:kappaMinVsd} for fixed values of the orientation angle. This figure also includes the prediction of \eqref{eq:kappaCirc} as well as the common mean field approximation that a pore opening of width $d$ can sustain a pressure of the order $\gamma / d$. As expected, the circular approximation agrees with the exact interface in the limit where the opening width is small. However, already when $d \gtrsim r/5$, say, the circular approximation can no longer be said to be accurate, in particular not for openings parallel to the direction of gravity. The circular approximation nevertheless matches the exact result much more closely than the mean field approximation, which does not even capture the correct behavior for small values of $d$. The small-$d$ disagreement is partly due to the choice of the contact angle, $\theta_0$, which we have chosen to equal $\pi/2$ in this work. For this particular value $\cos(\theta_0 ) = 0$ and this leads to an asymptotic behavior which is fundamentally different than when $\cos(\theta_0)$ is finite. To see this, we first note that \eqref{eq:kappaCirc} reduces to
	\begin{equation}
		\kappa_{\text{circ}}
		\sim 
		\frac{1}{r} \bigg( \frac{d}{r} \bigg)^{-1/2}
		\bigg( 1 - \frac{1}{8} \frac{d}{r} + \frac{3}{128} \bigg( \frac{d}{r} \bigg)^2  \bigg)
	\end{equation}
	in the limit of small $d/r$ when $\cos(\theta_0) = 0$. On the other hand, if $\cos(\theta_0)$ is strictly positive (yet arbitrarily small), \eqref{eq:kappaCirc} cannot be expanded in powers of $d/r$ directly. Instead, the expansion parameter must be $(d/r) (\cos(\theta_0) )^{-2}$, which obviously cannot be small if $\cos(\theta_0) = 0$. Expanding \eqref{eq:kappaCirc} to second order in this parameter gives
	\begin{equation}
		\kappa_{\text{circ}}
		\sim 
		\frac{2 \cos(\theta_0)}{r} \bigg( \frac{d}{r} \bigg)^{-1} 
		\bigg( 1 + \frac{1}{4} \tan^2(\theta_0) \bigg( \frac{d}{r} \bigg)^2  \bigg),
	\end{equation}
	which is easily seen to differ from the case where $\theta_0 = \pi/2$. Had we chosen to consider the exact interface for $\theta_0 < \pi/2$, these asymptotic relations suggest that the mean field approximation would most likely have captured the correct power of $d/r$ in the small-$d$ limit and only be in error by a constant factor proportional to $\cos(\theta_0)$. For finite values of $d/r$ the accuracy of the mean field approximation would, however, be very poor no matter the value of $\theta_0$, just as for the circular approximation.

	\subsection{The distribution of the left-end curvature in a porous medium}
	Based on Figure \ref{fig:kappaMinRatio} it is not hard to guess that the probability density function (PDF), $p(\kappa)$, with $\kappa = \kappa_L$  at the point of breaking differs from the PDF with $\kappa = \kappa_{\text{circ}}$. First of all, the exact interface does not exist for all combinations of $d$ and $\xi$, and for these openings it is natural to define $\kappa_L = 0$. After all, the interface cannot sustain any pressure difference when it does not exist. For that reason $p(\kappa_L)$ must be the sum of a delta function distribution centered at $\kappa_L = 0$ and a continuous distribution. In contrast, $p(\kappa_{\text{circ}})$ is continuous everywhere. Secondly, as discussed in the previous section, small values of $\kappa_L$ are much more likely than small values of $\kappa_{\text{circ}}$. As a consequence, $p(\kappa_{L})$ will have more weight distributed among small curvatures than $p(\kappa_{\text{circ}})$. Finally, the tails of the PDFs are expected to behave similarly, i.e. decay at roughly the same rate. This is due to the fact that large curvatures are found in narrow openings only, and because the exact interface approaches the circular approximation as the width becomes small.

\begin{figure}
		\centering
		\includegraphics[scale=0.7]{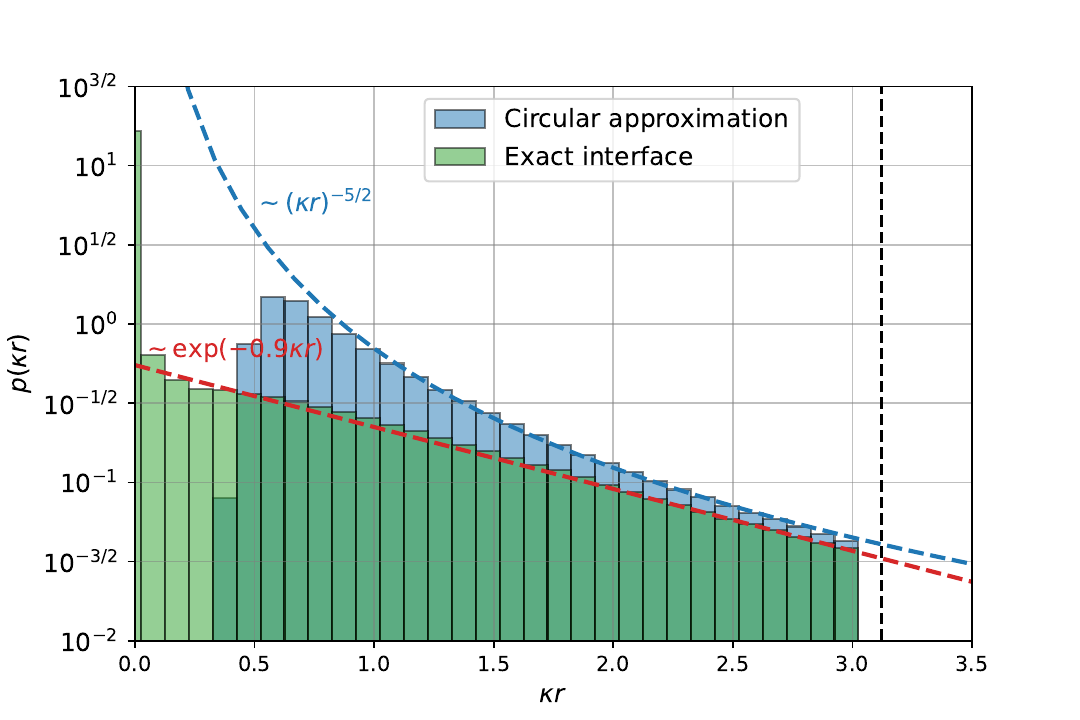}
		\caption{The probability density function for the left-end curvature of the exact interface as well as the curvature of the circular approximation. Both PDFs are based on the opening widths being sampled using a Delaunay triangulation of the obstacle centers. Since no two obstacle centers are allowed to be closer than $2.1 r$, both distributions are cut off at $\kappa r \simeq 3.12$, here indicated by the black dashed vertical line. The cut-off value follows from \eqref{eq:kappaCirc} when setting $d = r/10$.}
		\label{fig:kappaDist}
	\end{figure}

	In order to substantiate these claims, we compute approximations for the PDFs for the porous medium shown in Figure \ref{fig:obstacleConfiguration} based on a Delaunay triangulation of the obstacle centers. To be precise, the openings from which we compute $\kappa_L$ and $\kappa_{\text{circ}}$ correspond to the pairs of obstacles that share an edge in the triangulation. The result of this computation is shown in Figure \ref{fig:kappaDist}, which has been produced using $4.7 \times 10^6$ samples for both $\kappa_L$ and $\kappa_{\text{circ}}$. The figure illustrates the delta function property of $p(\kappa_L)$ which, clearly, is not shared by $p(\kappa_{\text{circ}})$. The former is also much larger than the latter for, say, $\kappa \lesssim 0.4$ as expected. Moreover, in the range $2.5 \le \kappa r \le 3.0$, say, the distributions decay at very similar rates.

	As can also be seen in Figure \ref{fig:kappaDist}, the PDF of $\kappa_{\text{circ}}$ asymptotically follows the power law distribution $(\kappa r)^{-5/2}$. In contrast, the PDF of $\kappa_L$ is well approximated by the exponential distribution $\exp(-0.9 \kappa r)$ over a large range of curvatures. This difference is noteworthy, because it allows us to explain the origin of the disagreement between two different mean field theories for the linear size, $l_c$, below which fluid clusters remain trapped in the medium. Consider first the classical mean field argument as outlined, for example, by \cite{LarsonEtAl1977}. This argument assumes that a cluster becomes unstable when the hydrostatic pressure difference, $(\rho_{\text{out}} - \rho_{\text{in}})g l_c$, exceeds the pressure difference $\gamma/r$ that can be sustained by a typical opening. Equating these expressions leads to the prediction that clusters are stable if
	\begin{equation}\label{eq:clusterSizeMeanFieldClassical}
		l_c 
		\lesssim
		\frac{r}{\text{Bo}}, 
	\end{equation}
	where we have neglected the contribution from $\rho_{\text{in}}$ due to the parameter choice \eqref{eq:ndParameters}. Obviously, this result neglects the stochastic nature of the problem. \cite{MathiesenEtAl2023} recently refined the argument by assuming that a cluster can remain trapped only if all its openings can sustain the hydrostatic pressure difference across the cluster, thereby bringing randomness into play. Based on this assumption, they found that clusters can only be stable as long as
	\begin{equation}\label{eq:clusterSizeMeanFieldStochastic}
		l_c 
		\lesssim
		\frac{r}{\sqrt{\text{Bo}}}, 
	\end{equation}	
	which differs from \eqref{eq:clusterSizeMeanFieldClassical} due to the square root in the denominator. The difference turns out to be due to the fact that \cite{MathiesenEtAl2023} assumed an exponential distribution for the maximum sustainable pressure of a random opening. In fact, as shown in Appendix \ref{app:meanFieldTheory}, if their calculation is carried out using $p( \kappa r) \propto (\kappa r)^{-5/2}$, one finds that
	\begin{equation}\label{eq:clusterSizePowerLaw}
		l_c 
		\lesssim
		\frac{r}{\text{Bo}}
		\sum_{n = 0}^{\infty}
		a_n \text{Bo}^{n}
	\end{equation}
	with $a_0 = 1$, $a_1 = 2 \ln(2)/3$ and $a_2 = -(2 \ln(2)/3)^2/2$ in the limit where the Bond number is small. Since the leading coefficient of the power series is simply $1$, when based on a power law distribution, the argument of \cite{MathiesenEtAl2023} thus leads to the classical result \eqref{eq:clusterSizeMeanFieldClassical} in this limit.

	Now, when the Bond number becomes small, the exact interface approaches the circular approximation, and the PDF of $\kappa_L$ must therefore approach the PDF of $\kappa_{\text{circ}}$. As a consequence, the two mean field results \eqref{eq:clusterSizeMeanFieldClassical} and \eqref{eq:clusterSizeMeanFieldStochastic} are unified by the behavior of the exact interface: when $\text{Bo}$ is small, the classical result is obtained, and when $\text{Bo}$ is close to $1$, the result of \cite{MathiesenEtAl2023} is found. In this connection we emphasize, however, that both mean field results \eqref{eq:clusterSizeMeanFieldClassical} and \eqref{eq:clusterSizeMeanFieldStochastic} remain approximations. A discussion of their actual accuracy can be found in the paper by \cite{KlahnEtAl2026}.

	\section{Conclusions}\label{sec:conclusions}
	In this paper, we have studied the shape of static interfaces between two fluids in a two-dimensional porous-media flow. We have derived the equation \eqref{eq:phiEqFinal}, which makes it clear how the interface's shape is affected by surface tension, viscosity and gravity as well as by the nonlinear advection term. The equation is formulated in terms of the arclength coordinate system described in Section \ref{subsec:curvilinearCoordinates} and follows from the stress balance at the interface in combination with the Navier-Stokes and continuity equations. We emphasize that the equation is entirely general and is based only on the assumption that the fluid velocity normal to the interface vanishes. As such, the equation may also be used in other contexts than porous-media flow.

	Based on this equation, we have studied the interface geometry in the absence of flow. We have shown that the interface takes the shape of an elastic curve and thoroughly analyzed its stability properties. To do so, we have derived the eigenvalue problem \eqref{eq:fullEigenvalueProblem}, which predicts the interface's response when subjected to an infinitesimal irrotational disturbance. As argued, the interface becomes unstable at the first maximum of the quantity $P$ (see \eqref{eq:PDef}). Solving the eigenvalue problem, we have found that, at the point of instability, the exact interface can sustain a pressure difference which is often substantially smaller than what is predicted by the circular approximation when $\text{Bo} = 1$ and the outer fluid is much heavier than the inner fluid; for a specific opening this fact is illustrated by Figure \ref{fig:kappaMinRatio}, while Figure \ref{fig:kappaDist} makes this clear for a random opening.\\
	\\

	\noindent
	{\small \textbf{Funding.} The authors acknowledge support from the ESS lighthouse on hard materials in 3D, SOLID, funded by the Danish Agency for Science and Higher Education, Grant 8144-00002B.}\\
	
	\noindent
	{\small \textbf{Declaration of Interests.} The authors reports no conflict of interest.}
	
	
	\appendix
	
	\section{Vector calculus identities in $(s,n)$-coordinates}\label{app:vectorIdentities}
	The purpose of this appendix is to provide the expressions for the gradient, divergence and curl operators in the coordinate system introduced in Section \ref{subsec:curvilinearCoordinates}. In addition, the tensor derivative of a vector field is derived.

	To begin with, we note that the definitions of the normal vector \eqref{eq:tangentAndNormalDef} and the curvature \eqref{eq:curvatureDef} imply that
	\begin{equation}\label{eq:normalVecDeriv}
		\frac{\diff \bm{\hat{n}}_{\text{int}}}{\diff s}
		=
		\frac{\diff }{\diff s} \big( \bm{\hat{t}}_{\text{int}} \times \bm{\hat{z}} \big)
		=
		(\kappa_{\text{int}} \bm{\hat{n}}_{\text{int}}) \times \bm{\hat{z}}
		=
		\kappa_{\text{int}} \big( \bm{\hat{t}}_{\text{int}} \times \bm{\hat{z}} \big) \times \bm{\hat{z}}
		=
		- \kappa_{\text{int}} \bm{\hat{t}}_{\text{int}}.
	\end{equation}
	Combined with \eqref{eq:snPointIdentification} it follows from this result that changing $s$ and $n$ by $\Delta s$ and $\Delta n$, respectively, leads to a change in position given by
	\begin{equation}\label{eq:snDisplacement}
		\Delta \bm{r}
		=
		(1 - \kappa_{\text{int}} n) \bm{\hat{t}}_{\text{int}} \Delta s
		+ \bm{\hat{n}}_{\text{int}} \Delta n
	\end{equation}
	to first order in $\Delta s$ and $\Delta n$. The evaluation of the vector identities can now be carried out by comparing to the expressions for general curvilinear coordinates presented in Appendix 2 in the book by \cite{Batchelor1967}.

	If we let $f$ be a scalar function, its gradient is given by
	\begin{equation}\label{eq:snGradient}
		\nabla f
		=
		\frac{\bm{\hat{t}}_{\text{int}}}{1 - \kappa_{\text{int}} n} \frac{\partial f}{\partial s}
		+
		\bm{\hat{n}}_{\text{int}} \frac{\partial f}{\partial n}.
	\end{equation}
	Moreover, if $\bm{v} \equiv v_t \bm{\hat{t}}_{\text{int}} + v_n \bm{\hat{n}}_{\text{int}} + v_z \bm{\hat{z}}$ denotes a vector function, the expression for its divergence reads
	\begin{equation}\label{eq:snDivergence}
		\nabla \cdot \bm{v}
		=
		\frac{1}{1 - \kappa_{\text{int}} n} \bigg( \frac{\partial v_t}{\partial s} - \kappa_{\text{int}} v_n \bigg)
		+
		\frac{\partial v_n}{\partial n}
		+
		\frac{\partial v_z}{\partial z},
	\end{equation}
	while the curl of $\bm{v}$ can be shown to be
	\begin{equation}\label{eq:snCurl}
		\nabla \times \bm{v}
		=
		\frac{1}{1 - \kappa_{\text{int}} n}
		\begin{vmatrix}
			(1 - \kappa_{\text{int}} n) \bm{\hat{t}}_{\text{int}} & \bm{\hat{n}}_{\text{int}} & \bm{\hat{z}} \\
			\displaystyle{\frac{\partial }{\partial s}} & \displaystyle{\frac{\partial}{\partial n}} & \displaystyle{\frac{\partial}{\partial z}} \\
			(1 - \kappa_{\text{int}} n) v_t & v_n & v_z
		\end{vmatrix}.
	\end{equation}
	We have included the $z$-component of the vector field in these expressions, because it is needed when working with the vorticity \eqref{eq:vorticity}. Another thing to note is that the coordinate system $\{ \bm{\hat{t}}_\text{int}, \bm{\hat{n}}_\text{int}, \bm{\hat{z}}\}$ is left-handed by construction. The expression above therefore gives minus the curl in a right-handed coordinate system. As we apply the curl operator twice, this distinction is, however, irrelevant for the present purpose.

	We now derive the tensor derivative $\nabla \bm{v}$. By definition this is the linear map such that
	\begin{equation}\label{eq:tensorDerivDef}
		\big( \nabla \bm{v} \big) \Delta \bm{r}
		=
		\bm{v}(\bm{r} + \Delta \bm{r}) - \bm{v}(\bm{r})
	\end{equation}
	holds to first order in the displacement vector $\Delta \bm{r}$. Since we do not need the $z$-component of $\nabla \bm{v}$ in the present work, we write
	\begin{equation}
		\nabla \bm{v}
		=
		A_{11} \bm{\hat{t}}_{\text{int}} \otimes \bm{\hat{t}}_{\text{int}}
		+ A_{21} \bm{\hat{n}}_{\text{int}} \otimes \bm{\hat{t}}_{\text{int}}
		+ A_{12} \bm{\hat{t}}_{\text{int}} \otimes \bm{\hat{n}}_{\text{int}}
		+ A_{22} \bm{\hat{n}}_{\text{int}} \otimes \bm{\hat{n}}_{\text{int}}.
	\end{equation} 
	Using the expression \eqref{eq:snDisplacement} for the displacement vector in $(s,n)$-coordinates this leads to 
	\begin{equation}
		\big( \nabla \bm{v} \big) \Delta \bm{r}
		=
		(1 - \kappa_{\text{int}} n ) \Big( A_{11} \bm{\hat{t}}_{\text{int}}
		+ A_{21} \bm{\hat{n}}_{\text{int}} \Big) \Delta s
		+ \Big( A_{12} \bm{\hat{t}}_{\text{int}} 
		+ A_{22} \bm{\hat{n}}_{\text{int}} \Big) \Delta n.
	\end{equation}
	On the other hand we have
	\begin{equation}
		\begin{aligned}
			\bm{v}(\bm{r} + \Delta \bm{r}) - \bm{v}(\bm{r})
			& = 
			\Bigg( \bigg( \frac{\partial v_t}{\partial s} - \kappa_{\text{int}} v_n \bigg) \bm{\hat{t}}_{\text{int}}
			+
			\bigg( \frac{\partial v_n}{\partial s} + \kappa_{\text{int}} v_t \bigg) \bm{\hat{n}}_{\text{int}} \Bigg) \Delta s \\
			& +
			\Bigg( \frac{\partial v_t}{\partial n} \bm{\hat{t}}_{\text{int}}
			+
			\frac{\partial v_n}{\partial n} \bm{\hat{n}}_{\text{int}} \Bigg) \Delta n
		\end{aligned}
	\end{equation}
	to first order in $\Delta s$ and $\Delta n$. Comparing terms we therefore conclude that
	\begin{equation}\label{eq:gradu}
		\nabla \mathbf{v}
		=
		\frac{1}{1 - \kappa_\text{int} n} \Bigg( \bigg( \frac{\partial v_t}{\partial s} - \kappa v_n \bigg) \hat{\mathbf{t}}_{\text{int}}
		+ 
		\bigg( \frac{\partial v_n}{\partial s} + \kappa v_t \bigg) \hat{\mathbf{n}}_{\text{int}} \Bigg)
		\otimes \hat{\mathbf{t}}_{\text{int}}
		+
		\bigg(
		\frac{\partial v_t}{\partial n} \hat{\mathbf{t}}_{\text{int}}
		+ 
		\frac{\partial v_n}{\partial n} \hat{\mathbf{n}}_{\text{int}} 
		\bigg) \otimes \hat{\mathbf{n}}_{\text{int}}.
	\end{equation}

	\section{A numerical method for computing the interface in the no-flow case}\label{app:computeInterface}
	Computing the interface shape for fixed values of the opening width, $d$, the contact angle, $\theta_0$, the orientation angle, $\xi$, and the opening angle $\omega$, requires the simultaneous solution of \eqref{eq:turningAngleDef} and \eqref{eq:phiSimplified}. From elementary geometrical considerations one can show that the initial conditions are
	\begin{subequations}\label{eq:interfaceInitialConditions}
		\begin{equation}
			\bm{r}_\text{int}|_{s=0}
			=
			\bm{r}_\text{obs} 
			+
			r \cos(\xi + \omega) \bm{\hat{x}}
			+
			r \sin(\xi + \omega) \bm{\hat{y}}
		\end{equation}
		\begin{equation}
			\phi |_{s = 0}
			=
			\frac{\pi}{2} + \xi + \omega - \theta_0
		\end{equation}
		\begin{equation}
			\frac{\diff \phi}{\diff s} \bigg|_{s = 0}
			=
			- \kappa_{L},
		\end{equation}
	\end{subequations}
	and given the correct value for the interface curvature at the left obstacle, $\kappa_L$, the shape of the interface can be found by integrating the governing ODEs up to the point where the interface intersects the right obstacle using any off-the-shelf numerical integrator. Throughout this paper we have employed scipy's implementation of the fifth-order Dormand-Prince method with an embedded fourth-order scheme. All calculations have been executed with both the absolute and relative error tolerances being equal to $10^{-6}$, which guarantees the solution to be accurate enough for the present purpose. As such, the difficulty in calculating the interface lies in finding the correct value of $\kappa_L$.

	By definition, the correct value of the left-end curvature is the one that leads to the intersection angle between the interface and the right obstacle being equal to the contact angle. As a consequence, $\kappa_L$ can be computed by minimizing the difference between the intersection angle and contact angle. However, some care is needed when doing this, because the intersection angle is not defined for all values of $\kappa_L$; in fact, if the initial curvature is too large or too small, the solution of \eqref{eq:turningAngleDef} and \eqref{eq:phiSimplified} does not intersect the right obstacle. For that reason, we first construct a continuous search interval of $\kappa_L$-values, for which the interface indeed intersects the right obstacle.

	To construct this interval, we first find a single value $\kappa_L^\ast$ of the left-end curvature for which the interface intersects the right obstacle. We seek $\kappa_L^\ast$ by trial and error inside the interval $[0, 5 \kappa_{0}]$, where 
	\begin{equation}
		\kappa_{0}
		=
		\frac{2 \cos(\theta_0 - \omega)}{d + 2r(1 - \cos(\omega))},
	\end{equation} 
	is the curvature of the circular approximation as shown by \cite{KlahnEtAl2026} (see their equation (3.5)). Using $\kappa_L^\ast$, we finally construct the search interval by bisecting outwards, that is, we recursively halve the intervals $[0, \kappa_L^\ast]$ and $[ \kappa_L^\ast, 5 \kappa_0 ]$ such that the midpoints lead to an intersection between the interface and the right obstacle. The recursions are terminated when each of the bisected intervals have a width smaller than $\kappa_0/1000$.

	\section{Finite element solution of the eigenvalue problem \eqref{eq:fullEigenvalueProblem}}\label{app:finiteElementFormulation}
	In this appendix we outline the numerical procedure that we have employed to solve \eqref{eq:fullEigenvalueProblem}. We have chosen to use the finite element method, which is based on the eigenvalue problem's weak form. To derive this form, we let $\Gamma$ and $\Omega$ denote the interface and the entire computational domain, respectively, and we approximate the unknown functions $\eta$ and $\Phi$ as
	\begin{equation}\label{eq:finiteElementExpansion}
		\eta(s) \simeq \sum_{i = 1}^{N_\Gamma} \eta_i l_i(s)
		\qquad \qquad \text{and} \qquad \qquad
		\Phi(\bm{r}) \simeq \sum_{i = 1}^{N_\Omega} \Phi_i L_i(\bm{r}).
	\end{equation}
	In these approximations, $l_i$ and $L_i$ are piecewise continuous polynomial basis functions that ``live'' on $\Gamma$ and $\Omega$, respectively. To be precise, we employ standard Lagrange elements for which the degrees of freedom are the nodal values of $\eta$ and $\Phi$. In the approximations \eqref{eq:finiteElementExpansion}, $N_\Gamma$ and $N_\Omega$ denote the total number of these degrees of freedom on $\Gamma$ and $\Omega$, respectively. In our computations we have taken the polynomials $L_i$ and $l_i$ to have the same degree, for in that case the interface and bulk representations make use of the same degrees of freedom on the interface; quite arbitrarily, we have chosen the polynomials to have degree 2. 
	
	Now, to derive the weak form of the Laplace equation \eqref{eq:laplaceEq}, we multiply it by the basis function $L_j$ and integrate over $\Omega$. Employing Green's theorem then gives that
	\begin{equation}\label{eq:laplaceDiscrete1}
		\int_{\Omega} (\nabla \Phi ) \cdot (\nabla L_j) \diff A
		=
		\int_{\partial \Omega} (\nabla \Phi) \cdot \bm{\hat{n}}_{\Omega} L_j \diff s,
	\end{equation}
	in which $\partial \Omega$ denotes the circumference of $\Omega$ and $\bm{\hat{n}}_{\Omega}$ its outward pointing normal vector. To make progress form here, we note that the part of $\partial \Omega$ lying on the obstacles does not contribute to the right hand side due to the impermeability condition $(\nabla \Phi) \cdot \bm{\hat{n}}_\Omega = 0$. Moreover, on the rectangle part of $\Omega$ we enforce $\Phi = 0$, and since the test function $L_j$ should also satisfy this condition, this leaves the interface the only part of $\partial \Omega$ contributing to the right hand side integral. (In practice this means that the condition $\Phi = 0$ is enforced strongly and that the equation \eqref{eq:laplaceDiscrete1} should only be considered for those $j$ corresponding to nodes away from the rectangular boundary; in order to avoid a too heavy notation, we ignore this technical detail in the following.) Making use of the kinematic condition at the interface \eqref{eq:kinematicCondition} we thus find that
	\begin{equation}\label{eq:laplaceDiscrete2}
		\int_{\Omega} (\nabla \Phi ) \cdot (\nabla L_j) \diff A
		=
		- \nu \int_{\Gamma} \eta L_j \diff s,
	\end{equation}
	the minus sign stemming from the fact that the normal coordinate $n$ in \eqref{eq:kinematicCondition} is positive in the opposite direction of $\bm{\hat{n}}_\Omega$. This is the weak form of the Laplace equation (taking into account the kinematic boundary condition) that we implement numerically.

	The weak form of the normal stress balance \eqref{eq:dynamicCondition} is obtained completely analogously. We multiply the equation by the test function $l_j$ and integrate over the interface. Integrating the term containing the second $s$-derivative of $\eta$ by parts gives
	\begin{equation}\label{eq:normalStressDiscrete1}
		\int_{\Gamma} \bigg(
		\gamma \frac{\partial \eta}{\partial s} \frac{\partial l_j}{\partial s}
		+ 
		\big(
		\rho_\text{out} g (\bm{\hat{y}} \cdot \bm{\hat{n}}_{\text{int}, 0}) 
		- \gamma \kappa_{\text{int}, 0}^2
		\big) \eta l_j
		\bigg) \diff s
		- \gamma \bigg[ \frac{\partial \eta}{\partial s} l_j \bigg]_{s = 0}^{s = S}
		=
		\nu \rho_{\text{out}} \int_{\Gamma} \Phi l_j \diff s. 
	\end{equation}
	The requirement that the contact angle should be constant is taken into account by substituting the expression for $\partial \eta / \partial s$ from  \eqref{eq:etaEndPointCondition} into the boundary term above. This is the weak form of the normal stress balance (taking into account the constant contact angle condition) that we implement numerically.

	If we now let $\bm{\eta} = [\eta_1, \eta_2, ..., \eta_{N_\Gamma}]$ and $\bm{\Phi} = [\Phi_1, \Phi_2, ..., \Phi_{N_\Omega}]$ be the vectors containing the nodal values of $\eta$ and $\Phi$, inserting the polynomial approximations \eqref{eq:finiteElementExpansion} into the equations \eqref{eq:laplaceDiscrete2} and \eqref{eq:normalStressDiscrete1} leads to the generalized eigenvalue problem
	\begin{equation}\label{eq:generalizedEigenvalueProblem}
		\begin{bmatrix}
			\mathsfbi{A}^{(\Phi)}               & \bm{0}_{N_\Omega \times N_\Gamma} \\
			\bm{0}_{N_\Gamma \times N_\Omega} & \mathsfbi{A}^{(\eta)} 
		\end{bmatrix}
		\begin{bmatrix}
			\bm{\Phi} \\
			\bm{\eta}
		\end{bmatrix}
		=
		\nu 
		\begin{bmatrix}
			\bm{0}_{N_\Omega \times N_\Gamma}  & - \mathsfbi{B} \\
			\rho_{\text{out}} \mathsfbi{B}^{T} & \bm{0}_{N_\Gamma \times N_\Omega} 
		\end{bmatrix}
		\begin{bmatrix}
			\bm{\Phi} \\
			\bm{\eta}
		\end{bmatrix}.
	\end{equation}
	The sizes of the blocks containing only zeros are indicated by the subscripts, while the matrices $\mathsfbi{A}^{(\eta)}$, $\mathsfbi{A}^{(\Phi)}$ and $\mathsfbi{B}$ are defined as
	\begin{subequations}
		\begin{equation}\label{eq:matrixElements1}
			\mathsfbi{A}^{(\eta)}_{ij} = \int_{\Gamma} \bigg(
			\gamma \frac{\partial l_i}{\partial s} \frac{\partial l_j}{\partial s}
			+ 
			\big(
			\rho_\text{out} g (\bm{\hat{y}} \cdot \bm{\hat{n}}_{\text{int}, 0}) 
			- \gamma \kappa_{\text{int}, 0}^2
			\big) l_i l_j
			\bigg) \diff s
			- \gamma \bigg[ \frac{\partial l_i}{\partial s} l_j \bigg]_{s = 0}^{s = S},
		\end{equation}
		\begin{equation}\label{eq:matrixElements2}
			\mathsfbi{A}^{(\Phi)}_{ij} = \int_{\Omega} (\nabla L_i) \cdot (\nabla L_j) \diff A,
		\end{equation}
		\begin{equation}\label{eq:matrixElements3}
			\mathsfbi{B}_{ij}          = \int_\Gamma l_i L_j \diff s. 
		\end{equation}
	\end{subequations}
	Due to the local nature of the basis functions, these matrices are all sparse, and we construct them using the finite element framework FEniCSx. Using this library, the construction of both \eqref{eq:matrixElements2} and \eqref{eq:matrixElements3} are straightforward; in contrast, evaluating \eqref{eq:matrixElements1} requires a little effort, because $\bm{\hat{y}} \cdot \bm{\hat{n}}_{\text{int, 0}}$ and $\kappa_{\text{int}, 0}$ vary along the interface. We circumvent this issue by interpolating $\bm{\hat{y}} \cdot \bm{\hat{n}}_{\text{int}, 0}$ and $ 
	\kappa_{\text{int}, 0}^2$ by continuous piecewise polynomials of order 4. Having constructed the individual matrices, we assemble and solve the eigenvalue problem using the PETSc extension SLEPc.

	\section{A proof for the fact that the interface becomes unstable when $\diff P / \diff \omega = 0$}\label{app:stabilityCriteria}
	In Section \ref{subsec:modeCharateristics} we stated that the interface becomes unstable when $\diff P / \diff \omega = 0$. In this appendix, we prove this statement.

	To do so, we first show that if an eigenvalue $\nu$ of the problem \eqref{eq:fullEigenvalueProblem} is not identically zero, it must be either purely real or imaginary. Suppose therefore that $\nu \neq 0$ and consider the weak form of the Laplace equation \eqref{eq:laplaceDiscrete2}. Upon using the complex conjugate of the potential, $\Phi^*$, as the test function, this equation becomes
	\begin{equation}\label{eq:EOperator}
		\underbrace{\int_{\Omega} |\nabla \Phi |^2}_{\equiv E[\Phi]} \diff A
		=
		- \nu \int_{\Gamma} \eta \Phi^{*} \diff s.
	\end{equation}
	If the eigenvalue is not zero, the functional $E[\Phi]$ is strictly positive (provided, of course, that we exclude the trivial solution where $\Phi$ and $\eta$ are simultaneously zero everywhere in the domain). If $\Phi \neq 0$ somewhere in the domain, this follows directly because $\nabla \Phi$ must then also be finite somewhere in the domain due to the boundary condition $\Phi = 0$ on the rectangle. If on the other hand $\eta \neq 0$ somewhere on the interface, the kinematic boundary condition \eqref{eq:kinematicCondition} ensures that $\nabla \Phi$ is non-zero at the interface. Consider next the weak form of the normal stress balance where the test function has been chosen as the complex conjugate of the normal displacement, $\eta^*$. To avoid a too complicated notation, we define the operator $\mathcal{L}$ through the relation
	\begin{equation}\label{eq:LOperator}
		\mathcal{L} [\eta] 
		\equiv 
		\gamma \bigg( \frac{\partial^2\eta}{\partial s^2} + \kappa_{\mathrm{int},0}^2 \, \eta \bigg) - \rho_{\mathrm{out}} \, g \, (\hat{\boldsymbol{y}} \cdot \hat{\boldsymbol{n}}_{\mathrm{int},0}) \, \eta,
	\end{equation}
	with which the weak form can be written as 	
	\begin{equation}\label{eq:QOperator}
		\underbrace{- \int_{\Gamma} \eta^* \mathcal{L}[\eta] \diff s}_{\equiv Q[\eta]}
		=
		\nu \rho_{\text{out}} \int_{\Gamma} \eta^* \Phi \diff s.
	\end{equation}
	Using integration by parts as in \eqref{eq:normalStressDiscrete1}, it follows from the boundary condition \eqref{eq:etaEndPointCondition} that $Q[\eta]$ is real. Furthermore, comparing the right hand sides of \eqref{eq:EOperator} and \eqref{eq:QOperator}, it follows that $E[\Phi]$ and $Q[\eta]$ are related as
	\begin{equation}\label{eq:EQRelation}
		E[\Phi] = - \frac{1}{\rho_{\text{out}}} \frac{\nu}{\nu^*} Q[\eta],
	\end{equation}
	where $\nu^*$ is the complex conjugate of $\nu$. Since $Q[\eta]$ is real and $E[\Phi]$ is positive, there is only one way this relation can be true: $\nu = \pm \nu^*$; when $Q[\eta]$ is positive, $\nu$ must be imaginary, and when $Q[\eta]$ is negative, $\nu$ must be real.

	Secondly, we note that the eigenvalues must come in negated pairs, $\pm \nu$. This is implied directly by the fact that if $(\nu, \eta, \Phi)$ solves \eqref{eq:fullEigenvalueProblem}, then so does $(-\nu, \eta, -\Phi)$. Consequently, if a real eigenvalue exists, the interface must be unstable, since one member of the pair $\pm \nu$ is positive. Now, from our finite element computations we know that the interface is stable, and hence that all eigenvalues are purely imaginary, when $\omega$ is small. Moreover, the eigenvalues depend continuously on $\omega$. As $\omega$ increases, the interface therefore becomes unstable when an eigenpair $\pm \nu$ collides at the origin and leaves this point again along the real axis. In other words, the interface can only become unstable through a neutral mode, that is, a mode having $\nu = 0$. The equation $\mathcal{L}[f] = 0$ (supplemented with the boundary condition \eqref{eq:etaEndPointCondition}) having a non-trivial solution is therefore a necessary condition for instability. Furthermore, our finite element computations suggest that it is in fact also sufficient; in our experiments, an eigenpair approaching the origin along the imaginary axis never left it again along the same axis.

	Finally, we show that the interface becomes unstable exactly when $\diff P/\diff \omega = 0$. To see that this equation implies instability, we consider the family of exact interfaces as a function of $\omega$. If the two exact interfaces $\bm{r}_{\text{int}}$ and $\bm{r}_{\text{int}, 0}$ are separated by the difference $\Delta \omega$, we have
	\begin{equation}\label{eq:exactInterfaceFamiliy}
		\bm{r}_{\text{int}} 
		= 
		\bm{r}_{\text{int}, 0}
		+
		\Delta \omega \bigg( 
		\frac{\partial \eta}{\partial \omega} \bm{\hat{n}}_{\text{int}, 0} 
		+ \frac{\partial \chi}{\partial \omega} \bm{\hat{t}}_{\text{int}, 0}
		\bigg)
	\end{equation} 
	to first order in $\Delta \omega$. This relation is of the same form as the perturbation expansion of the interface in \eqref{eq:perturbationExpansion}, and following the same steps as in the derivation of the normal stress balance \eqref{eq:dynamicCondition} in Section \ref{subsec:eigenvalueProblem} we find that
	\begin{equation}\label{eq:LRelatedToP}
		\mathcal{L} \bigg[ \frac{\partial \eta}{\partial \omega}\bigg]
		=
		\frac{\diff P}{\diff \omega}.
	\end{equation}
	In fact, the derivation applies without change, and since \eqref{eq:exactInterfaceFamiliy} meets the obstacles at the angle $\theta_0$ for all $\omega$, the derivative $\partial \eta/\partial \omega$ must satisfy the boundary condition \eqref{eq:etaEndPointCondition}. Because $\partial \eta/ \partial \omega$ is non-zero, $\diff P / \diff \omega = 0$ implies that a non-trivial solution to $\mathcal{L}[\eta] = 0$ satisfying the correct boundary exists, and hence that the interface must be unstable. On the other hand, if $f$ is the non-trivial solution to $\mathcal{L}[f] = 0$ at the smallest value of $\omega$ where this is possible, we must necessarily have $\diff P/\diff \omega = 0$. To that end, consider the regular Sturm-Liouville problem $-\mathcal{L}[f] = \lambda f$ with $f$ satisfying the boundary condition \eqref{eq:etaEndPointCondition}. From numerical computations we have found that when $\omega$ is sufficiently small, there are no solutions with $\lambda < 0$. Since the eigenvalues depend continuously on $\omega$, $f$ must be the fundamental mode of $-\mathcal{L}$. Accordingly, $f$ has no zeros along the interface. From integrating along the interface we therefore find that
	\begin{equation}\label{eq:dPdomegaInt}
		\frac{\diff P}{\diff \omega} \int_{\Gamma} f \diff s
		=
		\int_{\Gamma} \frac{\diff P}{\diff \omega} f \diff s
		=
		\int_{\Gamma} \mathcal{L} \bigg[ \frac{\partial \eta}{\partial \omega} \bigg] f \diff s
		=
		\int_{\Gamma} \frac{\partial \eta}{\partial \omega} \mathcal{L} [f] \diff s
		=
		0,
	\end{equation}	
	where the third equality follows from the fact that $\mathcal{L}$ is self-adjoint. This implies that $\diff P / \diff \omega = 0$ and thus completes the proof.

	\section{The mean field theory of \cite{MathiesenEtAl2023} when based on a power law distribution}\label{app:meanFieldTheory}
	The purpose of this appendix is to derive the result \eqref{eq:clusterSizePowerLaw} using the argument of \cite{MathiesenEtAl2023} in combination with the power law distribution $p(\kappa r) \sim (\kappa r)^{-5/2}$ for the curvature of the interface. When the flow can be neglected, the pressure difference across an interface is simply $\Delta p = \gamma \kappa$, and the PDF of the non-dimensional pressure difference $\eta \equiv \Delta p/(\rho_{\text{out}} g r)$ is therefore given by
	\begin{equation}\label{eq:etaPDF}
		p(\eta)
		\sim
		\text{Bo}^{-3/2} \eta^{-5/2}.
	\end{equation}
	From this it follows that the probability, $P$, that a random opening can sustain the hydrostatic pressure difference $(\rho_{\text{out}} - \rho_{\text{in}})g l_c$ across the cluster is
	\begin{equation}
		P 
		=
		\int_{l_c/r}^{\infty} p(\eta) \diff \eta
		\sim
		\big( \text{Bo} (l_c/r) \, \big)^{-3/2}.
	\end{equation}
	Now, if a cluster has linear size $l_c$, it must approximately have $N = O(l_c/r)$ openings. As a consequence, the probability that all openings can sustain the weight scales as 
	\begin{equation}
		P^N
		\sim
		\big( \text{Bo} \times  (l_c/r) \, \big)^{-3(l_c/r)/2}. 
	\end{equation}
	The final expression for the cluster size then follows from assuming that a cluster becomes unstable when $P^N = 1/2$. In general, this equation can only be solved in terms of special functions. However, in the limit of small $\text{Bo}$, it allows an asymptotic solution of the form
	\begin{equation}
		l_c 
		\lesssim
		\frac{r}{\text{Bo}}
		\sum_{n = 0}^{\infty}
		a_n \text{Bo}^{n}.
	\end{equation}
	Inserting this expression into $P^N = 1/2$ and comparing powers of $\text{Bo}$, one finds that $a_0 = 1$, $a_1 = 2 \ln(2)/3$ and $a_2 = -(2 \ln(2)/3)^2/2$ for the first three coefficients in the power series. This concludes our derivation of the result \eqref{eq:clusterSizePowerLaw}.



\begin{thebibliography}{40}
		\bibitem[Baratta et al. (2023)]{BarattaEtAl2023}
		{\sc Baratta, I. A., Dean, J. P., Dokken, J. S., Habera, M., Hale, J. S., Richardson, C. N., Rognes, M. E., Scroggs, M. W., Sime, N. \& Wells, G. N.} 2023 {DOLFINx: the next generation FEniCS problem solving environment.} Zenodo.
		
				
		\bibitem[Batchelor\ (1967)]{Batchelor1967}
		{\sc Batchelor, G. K.} 1967 {An Introduction to Fluid Dynamics}, Cambridge, UK: {\it Cambridge University Press}.
		
		
		\bibitem[Blunt\ (2017)]{Blunt2017}
		{\sc Blunt, M. J.} 2017 {Multiphase flow in permeable media}, Cambridge, UK: {\it Cambridge University Press}.
		
		
		\bibitem[Cieplak \& Robbins\ (1988)]{CieplakRobbins1988}
		{\sc Cieplak, M. \& Robbins, M. O.} 1988 {Dynamical Transition in Quasistatic Fluid Invasion in Porous Media}, {\it Phys. Rev. Lett.} {\bf 60}, 2042-2046.
		
		
		\bibitem[Cieplak \& Robbins\ (1990)]{CieplakRobbins1990}
		{\sc Cieplak, M. \& Robbins, M. O.} 1990 {Influence of contact angle on quasistatic fluid invasion of porous media}, {\it Phys. Rev. B} {\bf 41}, 11508-11522.
	
		
		
		\bibitem[Gross \& Reusken\ (2011)]{GrossReusken2011}
		{\sc Gross, S. \& Reusken, A.} 2011 {Numerical Methods for Two-phase Incompressible Flows} {\bf Vol 1}, Springer, Berlin/Heidelberg.
		
		
		\bibitem[Haines\ (1930)]{Haines1930}
		{\sc Haines, W. B.} 1930 {Studies in the physical properties of soil. V. The hysteresis effect in capillary properties, and the modes of moisture distribution associated therewith}, {\it J. Agr. Sci.} {\bf 20}(1), 97-116.
		
		
		\bibitem[Higgins et al. (1977)]{HigginsEtAl1977}
		{\sc Higgins, B. G., Silliman, W. J., Brown, R. A. \& Scriven, L. E.} 1977 {Theory of meniscus shape in film flows. A synthesis.}, {\it IEC Fundam.} {\bf 16}, 393.
		
		
		\bibitem[Higgins \& Scriven (1979)]{HigginsScriven1979}
		{\sc Higgins, B. G. \& Scriven, L. E.} 1979 {Interfacial Shape and Evolution Equations for Liquid Films and Other Viscocapillary Flows}, {\it Ind. Eng. Chem. Fundam.} {\bf 18}, 3, 208-215.
		
		
		\bibitem[Irannezhad et al. (2023)]{IrannezhadEtAl2023}
		{\sc Irannezhad, A., Primkulov, B. K., Juanes, R. \& Zhao, B.} 2023 {Fluid-fluid displacement in mixed-wet porous media}, {\it Phys. Rev. Fluids} {\bf 8}, L012301.
		
		
		\bibitem[Klahn et al. (2026)]{KlahnEtAl2026}
		{\sc Klahn, M., Linga, G., Le Borgne, T. \& Mathiesen, J.} 2026 {Stability of trapped fluid clusters in two-phase porous media flow}, {\it J. Fluid Mech.} {\bf 1039}, A8.
		
		
		\bibitem[Lamb (1895)]{Lamb1895}
		{\sc Lamb, H.} 1895 {Hydrodynamics, 1. Ed.} Cambridge, UK: Cambridge Univ. Press.
		
		
		\bibitem[Larson et al.\ (1977)]{LarsonEtAl1977}
		{\sc Larson, R. G., Scriven, L. E. \& Davis, H. T.} 1977 {Percolation theory of residual phases in porous media}, {\it Nature} {\bf 268}, 409-413.
		
		
		\bibitem[Lin et al. (2019)]{LinEtAl2019}
		{\sc Lin, Q., Bijeljic, B., Berg, S., Pini, R., Blunt, M. J. \& Krevor, S.} 2019 {Minimal surfaces in porous media: Pore-scale imaging of multiphase flow in an altered-wettability Bentheimer sandstone}, {\it Phys. Rev. E} {\bf 99}, 063105.
		
				
		
		\bibitem[Logg et al. (2012)]{LoggEtAl2012}
		{\sc Logg, A., Mardal, K.-A. \& Wells, G.} 2012 {Automated solution of differential equations by the finite element method: The FEniCS book}, {\bf Vol. 84}, Springer Science \& Business Media.
	
		
		\bibitem[M\aa{}l\o{}y et al. (1992)]{MaaloyEtAl1992}
		{\sc M\aa{}l\o{y}, K. J., Furuberg, L., Feder, J. \& J\o{}sang} 1992 {Dynamics of Slow Drainage in Porous Media}, {\it Phys. Rev. Lett.} \textbf{68}(14), 2161-2164.
		
		
		\bibitem[M\aa{}l\o{}y et al. (2021)]{MaaloyEtAl2021}
		{\sc M\aa{}l\o{y}, K. J., Moura, M., Hansen, A., Flekk\o{}y, E. G. \& Toussaint, R.} 2021 {Burst Dynamics, Upscaling and Dissipation of Slow Drainage in Porous Media}, {\it Front. Phys.} \textbf{9}:796019.
		
		
		\bibitem[Mathiesen et al.\ (2023)]{MathiesenEtAl2023}
		{\sc Mathiesen, J., Linga, G., Misztal, M., Renard, F. \& Le Borgne, T.} 2023 {Dynamic Fluid Connectivity Controls Solute Dispersion in Multiphase Porous Media Flow}, {\it Geophys. Res. Lett.} \textbf{50}, e2023GL105233.
		
		
		\bibitem[Maxwell (1875)]{Maxwell1875}
		{\sc Maxwell, J. C.} 1875 {\it Capillary Action}, 9th edn. Encyclopaedia Brittanica.
		
		
		\bibitem[Primkulov et al.\ (2026)]{PrimkulovEtAl2026}
		{\sc Primkulov, B. K., Shamsi, Z., Qiu, Y., Jia, R. \& Juanes R.} 2026, {Post-breakthrough evolution of viscous fingering in micromodel porous media}, {\it J. Fluid Mech.} {\bf 1042}, R1.
		
		
		\bibitem[Rayleigh (1883)]{Rayleigh1883}
		{\sc Rayleigh, L.} 1883 {Investigation of the character of the equilibrium of an incompressible heavy fluid of variable density}, {\it Proc. London Math. Soc.} {\bf 14}: 170-77.
		
		
		
		\bibitem[Scanziani et al. (2020)]{Scanziani2020}
		{\sc Scanziani, A., Lin, Q., Alhosani, A., Blunt, M. J. \& Bijeljic, B.} 2020 {Dynamics of fluid displacement in mixed-wet porous media}, {\it Proc. R. Soc. A} {\bf 476}:20200040.
		
		
		\bibitem[Shewchuk\ (1996)]{Shewchuk1996}
		{\sc Shewchuk, J.} 1996 {Triangle: engineering a 2D quality mesh generator and delaunay triangulator}. In: Lin, M. C., Manocha, D. (editors) {\it Applied Computational Geometry: Towards Geometric Engineering. Lecture Notes in Computer Science} {\bf Vol. 1148}, 203-222. Springer, Berlin.
		
		
		\bibitem[Taylor (1950)]{Taylor1950}
		{\sc Taylor, G. I.} 1950 {The instability of liquid surfaces when accelerated in a direction perpendicular to their planes. I.}, {\it Proc. R. Soc. A} {\bf 201}(1065): 192-96.
		
		
		\bibitem[Wang et al.\ (2023)]{WangEtAl2023}
		{\sc Wang, Z., Pereira, J.-M., Sauret, E. \& Gan, Y.} 2023, {Wettability impacts residual trapping of immiscible fluids during cycling injection}, {\it J. Fluid Mech.} {\bf 961}, A19.
		
		
	\end{thebibliography}
\end{document}